\documentclass[11pt,letterpaper]{article}

\IfFileExists{latexml.sty}{\usepackage{latexml}}{\newif\iflatexml\latexmlfalse}

\usepackage[T1]{fontenc}
\usepackage[utf8]{inputenc}
\iflatexml
\newcommand{\carlito}{}\newcommand{\arimo}{}
\else
\usepackage{lmodern}
\usepackage[default,lining]{lato}
\usepackage[lining]{carlito}
\DeclareFontFamily{T1}{LatoW}{}
\DeclareFontShape{T1}{LatoW}{m}{n}{<-> Lato-Regular-T1-TLF--base}{}
\DeclareFontShape{T1}{LatoW}{m}{it}{<-> Lato-Italic-T1-TLF--base}{}
\DeclareFontShape{T1}{LatoW}{b}{n}{<-> Lato-Bold-T1-TLF--base}{}
\DeclareFontShape{T1}{LatoW}{b}{it}{<-> Lato-BoldItalic-T1-TLF--base}{}
\DeclareFontShape{T1}{LatoW}{m}{sl}{<-> ssub * LatoW/m/it}{}
\DeclareFontShape{T1}{LatoW}{b}{sl}{<-> ssub * LatoW/b/it}{}
\DeclareFontShape{T1}{LatoW}{bx}{n}{<-> ssub * LatoW/b/n}{}
\DeclareFontShape{T1}{LatoW}{bx}{it}{<-> ssub * LatoW/b/it}{}
\DeclareFontFamily{TS1}{LatoW}{}
\DeclareFontShape{TS1}{LatoW}{m}{n}{<-> ssub * lato-TLF/m/n}{}
\DeclareFontShape{TS1}{LatoW}{m}{it}{<-> ssub * lato-TLF/m/it}{}
\DeclareFontShape{TS1}{LatoW}{b}{n}{<-> ssub * lato-TLF/b/n}{}
\DeclareFontShape{TS1}{LatoW}{b}{it}{<-> ssub * lato-TLF/b/it}{}
\DeclareFontShape{TS1}{LatoW}{bx}{n}{<-> ssub * lato-TLF/b/n}{}
\DeclareFontShape{TS1}{LatoW}{bx}{it}{<-> ssub * lato-TLF/b/it}{}

\DeclareFontFamily{T1}{CrltW}{}
\DeclareFontShape{T1}{CrltW}{m}{n}{<-> Crlt-tlf-t1--base}{}
\DeclareFontShape{T1}{CrltW}{m}{it}{<-> Crlt-Italic-tlf-t1--base}{}
\DeclareFontShape{T1}{CrltW}{b}{n}{<-> Crlt-Bold-tlf-t1--base}{}
\DeclareFontShape{T1}{CrltW}{b}{it}{<-> Crlt-BoldItalic-tlf-t1--base}{}
\DeclareFontShape{T1}{CrltW}{bx}{n}{<-> ssub * CrltW/b/n}{}
\DeclareFontShape{T1}{CrltW}{bx}{it}{<-> ssub * CrltW/b/it}{}
\DeclareFontFamily{TS1}{CrltW}{}
\DeclareFontShape{TS1}{CrltW}{m}{n}{<-> ssub * Crlt-TLF/m/n}{}
\DeclareFontShape{TS1}{CrltW}{b}{n}{<-> ssub * Crlt-TLF/b/n}{}
\DeclareFontFamily{T1}{ArmW}{}
\DeclareFontShape{T1}{ArmW}{m}{n}{<-> Arimo-tlf-t1--base}{}
\DeclareFontShape{T1}{ArmW}{b}{n}{<-> Arimo-Bold-tlf-t1--base}{}
\DeclareFontShape{T1}{ArmW}{bx}{n}{<-> ssub * ArmW/b/n}{}
\DeclareFontFamily{TS1}{ArmW}{}
\DeclareFontShape{TS1}{ArmW}{m}{n}{<-> ssub * Arimo-TLF/m/n}{}
\DeclareFontShape{TS1}{ArmW}{b}{n}{<-> ssub * Arimo-TLF/b/n}{}
\renewcommand*{\carlito}{\fontfamily{CrltW}\selectfont}
\newcommand*{\arimo}{\fontfamily{ArmW}\selectfont}

\usepackage{textcomp}
\usepackage[protrusion=false,expansion=false]{microtype}
\DisableLigatures[f]{encoding = *, family = *}
\input{glyphtounicode}\pdfgentounicode=1
\fi

\usepackage[letterpaper,left=72bp,right=72bp,top=72bp,height=655bp,
            headheight=0bp,headsep=0bp,footskip=0bp]{geometry}
\usepackage{xcolor}
\usepackage{graphicx}
\iflatexml\else\usepackage[absolute]{textpos}\fi
\usepackage[document]{ragged2e}
\usepackage{url}
\usepackage{etoolbox}
\usepackage[hidelinks]{hyperref}
\hypersetup{
  pdftitle={ChainIT Agentic Complete Commerce: Runtime Provable Identity, Authority, Compliance, and Governed Execution for AI-Initiated Commerce},
  pdfauthor={Jeremy Blackburn, Tim Hines, Matthew Koepp, Russell Lessard, Jason Patrick},
  pdfsubject={ChainIT Agentic Complete Commerce (CIT-AC-EWP-1.4)},
  pdfkeywords={agentic commerce, agentic authority, AI agents, delegated authority, agent identity, execution authorization, runtime compliance, transaction evidence, payment security, ChainIT}
}

\definecolor{body}{HTML}{24313A}
\definecolor{cgreen}{HTML}{4F6228}
\definecolor{fgray}{HTML}{BFBFBF}
\definecolor{cgray}{HTML}{5C6872}
\definecolor{cname}{HTML}{181E2A}
\definecolor{cnavy}{HTML}{1B2A4A}
\definecolor{crule}{HTML}{CAD3DD}

\renewcommand{\normalsize}{\fontsize{11bp}{14.23bp}\selectfont}
\AtBeginDocument{\normalsize\color{body}\lineskiplimit=-\maxdimen\lineskip=0bp}

\iflatexml
\newcommand{\nl}{ }\newcommand{\nlh}{}\newcommand{\pgbreak}{}\newcommand{\lsp}{}
\newcommand{\vgap}[1]{}\newcommand{\tabgap}[1]{}\newcommand{\pagetop}{}
\newcommand{\bul}{}\newcommand{\hangnum}{}\newcommand{\hbs}[1]{}\newcommand{\hbookmark}[2]{}
\newenvironment{acctab}[5]{\begin{tabular}{lll}}{\end{tabular}}
\newcommand{\trow}[3]{#3\\}\newcommand{\tcf}[2]{#2}\newcommand{\tc}[2]{&#2}\newcommand{\trule}[1]{}
\newcommand{\accfig}[3]{\includegraphics[width=#2bp]{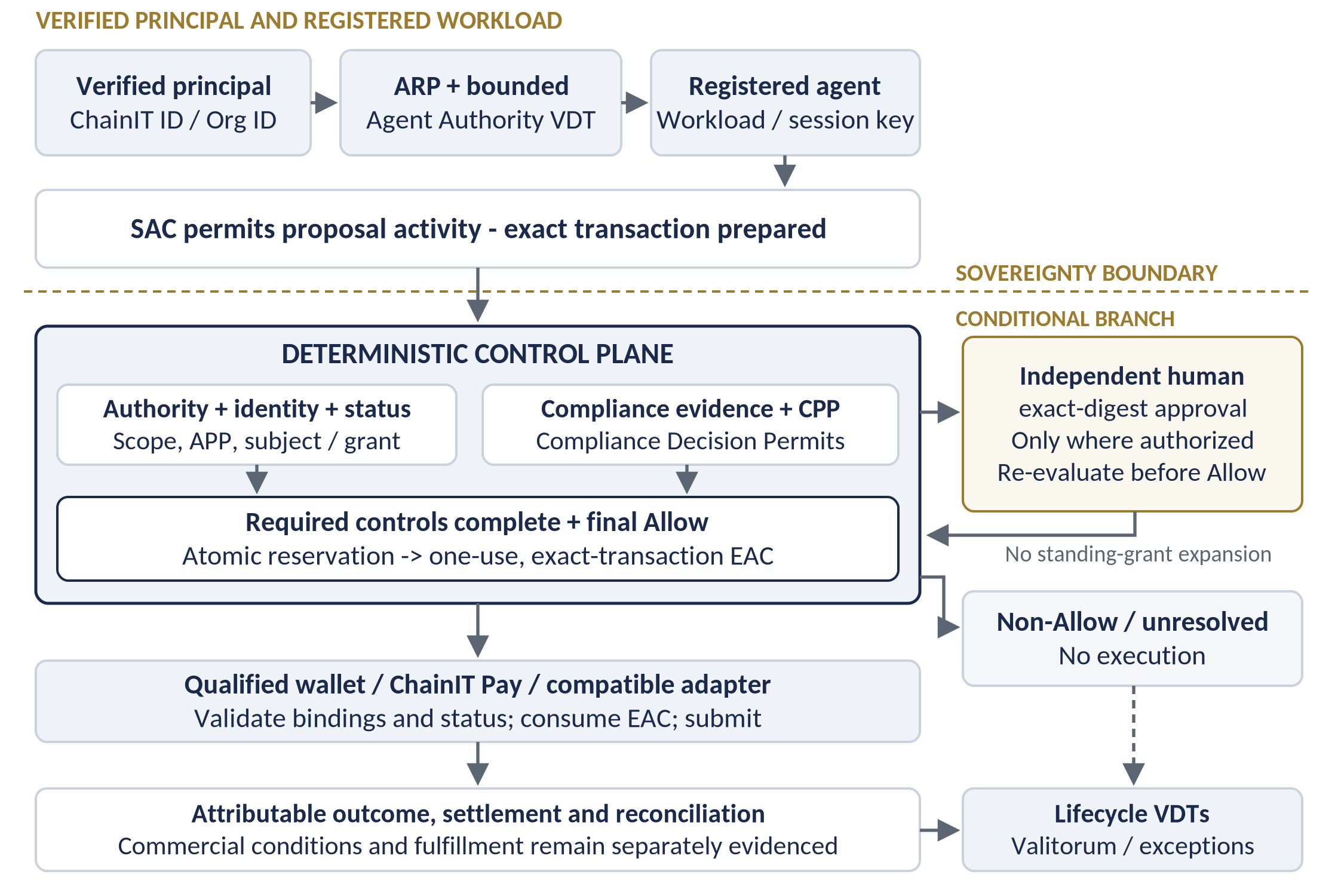}}
\newcommand{\navylink}[2]{\href{#1}{#2}}
\newcommand{\accarrow}{\textrightarrow}
\else
\newcommand{\accarrow}{{\fontfamily{lmr}\selectfont\textrightarrow}\pdffakespace}
\newcommand{\nl}{\newline}
\newcommand{\nlh}{\newline}
\newcommand{\pgbreak}{\vadjust{\penalty-10000}}
\newcommand{\lsp}{\hspace*{\fontdimen2\font}}
\newcommand{\vgap}[1]{\par\kern#1bp\relax}
\newcommand{\tabgap}[1]{\par\kern\dimexpr#1bp-\prevdepth\relax\nointerlineskip}
\newcommand{\pagetop}{\par\newpage\hrule height0bp\relax\prevdepth=0bp\relax}
\newcommand{\bul}{\leavevmode\llap{\makebox[18bp][l]{\textbullet}}}
\newcommand{\hangnum}{\leavevmode\hspace*{-18bp}}
\newcommand{\subbs}{16.4}
\newcommand{\hbs}[1]{\renewcommand{\subbs}{#1}}
\newcounter{accbm}
\newcommand{\hbookmark}[2]{\stepcounter{accbm}\pdfbookmark[#1]{#2}{accbm.\theaccbm}}
\makeatletter
\renewcommand{\section}{\@ifstar\acc@sec\acc@sec}
\newcommand{\acc@sec}[1]{\hbookmark{0}{#1}{\carlito\bfseries\fontsize{18bp}{21.6bp}\selectfont\color{cgreen}#1\par}}
\renewcommand{\subsection}{\@ifstar\acc@sub\acc@sub}
\newcommand{\acc@sub}[1]{\hbookmark{1}{#1}{\carlito\bfseries\fontsize{12.5bp}{\subbs bp}\selectfont\color{black}#1\par}}
\newcommand{\tabx}{0}\newcommand{\tP}{12.48}\newcommand{\tO}{3.36}\newcommand{\tfont}{}\newcommand{\tcol}{202934}
\newcommand{\rowH}{0}\newcommand{\rowfill}{FFFFFF}
\newcommand{\tstrut}{\vrule width0bp height\dimexpr\tP bp/2+\tO bp+3bp\relax depth\dimexpr\tP bp/2-\tO bp+3bp\relax}
\newenvironment{acctab}[5]{\par\begingroup\renewcommand{\tabx}{#1}\renewcommand{\tP}{#2}\renewcommand{\tO}{#3}%
  \renewcommand{\tfont}{#4}\renewcommand{\tcol}{#5}\offinterlineskip
  \renewcommand{\nl}{\newline\tstrut}\renewcommand{\nlh}{\newline\tstrut}}%
  {\par\endgroup\prevdepth=0bp\relax}
\newcommand{\trow}[3]{\hbox{\hskip\tabx bp\renewcommand{\rowH}{#1}\renewcommand{\rowfill}{#2}#3}}
\newcommand{\acc@cell}[2]{\hbox to #1bp{\rlap{\color[HTML]{\rowfill}\vrule width #1bp height \rowH bp depth 0bp}%
  \vbox to \rowH bp{\vss\hbox to #1bp{\hss\parbox{#1bp}{\centering\tfont\fontsize{10bp}{\tP bp}\selectfont\color[HTML]{\tcol}%
  \lineskiplimit=-\maxdimen\tstrut #2\par}\hss}\vss}}}
\newcommand{\tcf}[2]{\acc@cell{#1}{#2}}
\newcommand{\tc}[2]{\acc@cell{#1}{#2}}
\newcommand{\trule}[1]{\hbox{\hskip\tabx bp{\color{crule}\vrule width #1bp height 0.48bp depth 0bp}}}
\newcommand{\accfig}[3]{\hbox{\hskip#1bp\includegraphics[width=#2bp,height=#3bp]{figures/fig1-agent-control-model.png}}\prevdepth=0bp\relax}
\newcommand{\navylink}[2]{{\color{cnavy}\href{#1}{\acc@ul#2 \@nil}}}
\def\acc@ul#1 #2\@nil{\acc@ulw{#1}\ifx\relax#2\relax\else\acc@uls\acc@ul#2\@nil\fi}
\newcommand{\acc@ulw}[1]{\setbox0\hbox{#1}\rlap{\rule[-1.44bp]{\wd0}{0.48bp}}\box0}
\newcommand{\acc@uls}{\leaders\hrule height-0.96bp depth1.44bp\hskip\fontdimen2\font\relax}
\renewenvironment{abstract}{}{\par}
\makeatother
\fi

\title{ChainIT Agentic Complete Commerce: Runtime Provable Identity, Authority, Compliance, and Governed Execution for AI-Initiated Commerce}
\newcommand{\affil}{ChainIT, Utah, United States (\url{https://chainit.com})}
\author{Jeremy Blackburn\thanks{Chief Executive Officer, \affil} \and Tim Hines\thanks{Chief Product Officer, ChainIT} \and Matthew Koepp\thanks{Chief Technology Officer, ChainIT} \and Russell Lessard\thanks{Chief Compliance Officer, ChainIT} \and Jason Patrick\thanks{Chief Commercial Officer, ChainIT}}
\date{November 2026}

\begin{document}

\iflatexml
\maketitle
\else
\AddToHook{shipout/background}[accbg]{%
  \ifnum\value{page}=1
    \put(16.7bp,-817.05bp){\includegraphics[width=759.687bp,height=808.35bp]{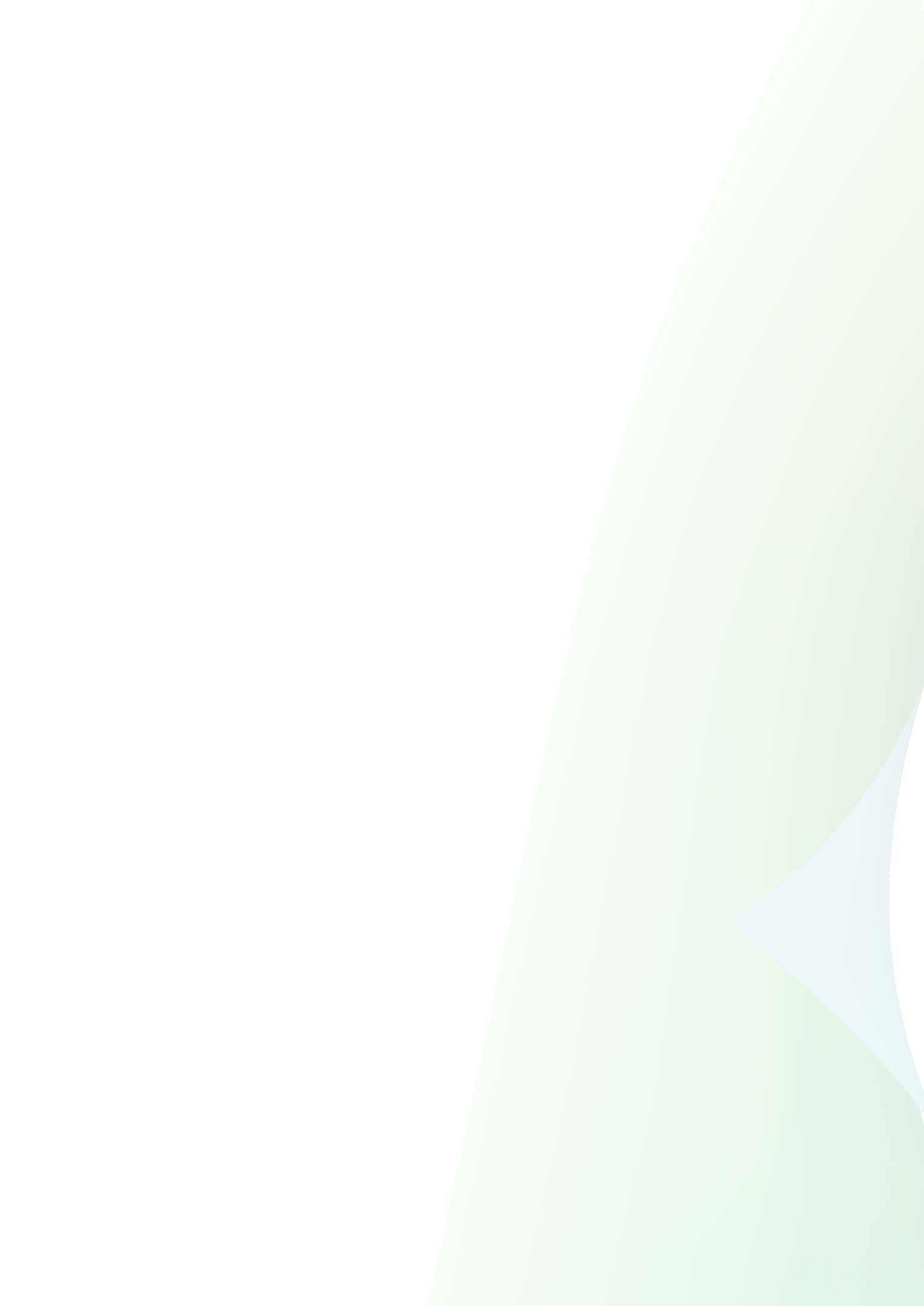}}%
    \put(430.6bp,-54.85bp){\includegraphics[width=134bp,height=38bp]{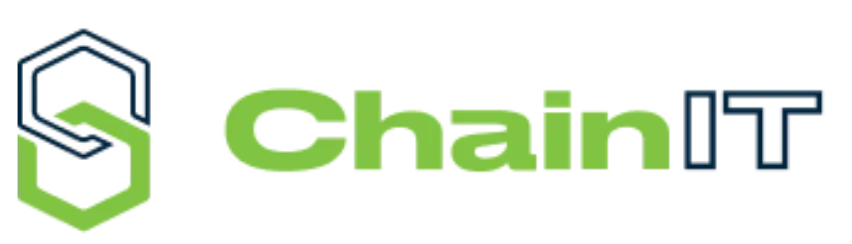}}%
  \else
    \put(9.35bp,-799.85bp){\includegraphics[width=679.688bp,height=790.35bp]{figures/background.png}}%
    \put(440.85bp,-56.5bp){\includegraphics[width=134bp,height=38bp]{figures/logo.png}}%
    \put(72bp,-757.2bp){\fontsize{10bp}{12bp}\selectfont\color{fgray}CIT-AC-EWP-1.4}%
    \put(342bp,-757.2bp){\fontsize{10bp}{12bp}\selectfont\color{fgray}- \thepage\ -}%
    \put(509.52bp,-758.6bp){\fontsize{9bp}{11bp}\selectfont\color{fgray}November 2026}%
  \fi}
\DeclareHookRule{shipout/background}{accbg}{before}{textpos}
\thispagestyle{empty}\pagestyle{empty}
\setlength{\TPHorizModule}{1bp}\setlength{\TPVertModule}{1bp}
\newcommand{\coverline}[3]{%
  \begin{textblock*}{612bp}(0bp,\dimexpr#1bp-30bp\relax)\centering #2\rule{0bp}{30bp}#3\par\end{textblock*}}
\coverline{90.7}{\carlito\fontsize{12bp}{14bp}\selectfont\color{cgreen}}{\href{https://chainit.com/product/digital-pay/}{\textls[62]{CHAINIT\kern0.62bp\ PAY}}}
\coverline{110.4}{\fontsize{9bp}{11bp}\selectfont\color{cgray}}{\href{https://chainit.com}{https://chainit.com}}
\coverline{128.9}{\fontsize{9bp}{11bp}\selectfont\color{cgray}}{CIT-AC-EWP-1.4\ \ \textbar\ \ November 24, 2026}
\coverline{251.3}{\bfseries\fontsize{36bp}{43bp}\selectfont\color{cgreen}}{ChainIT}
\coverline{304.6}{\bfseries\fontsize{36bp}{43bp}\selectfont\color{cgreen}}{Agentic}
\coverline{357.6}{\bfseries\fontsize{36bp}{43bp}\selectfont\color{cgreen}}{Complete Commerce}
\coverline{428.2}{\carlito\fontsize{12bp}{14bp}\selectfont\color{body}}{\textls[67]{Runtime\pdffakespace{} Provable\pdffakespace{} Identity,\pdffakespace{} Authority,\pdffakespace{} Compliance,}}
\coverline{451.0}{\carlito\fontsize{12bp}{14bp}\selectfont\color{body}}{\textls[67]{and\pdffakespace{} Governed\pdffakespace{} Execution\pdffakespace{} for\pdffakespace{} AI-Initiated\pdffakespace{} Commerce}}
\coverline{498.0}{\bfseries\fontsize{13bp}{15bp}\selectfont\color{cgray}}{An agent is a subject of authority,}
\coverline{521.8}{\bfseries\fontsize{13bp}{15bp}\selectfont\color{cgray}}{not a source of it.}
\coverline{602.6}{\arimo\fontsize{10bp}{12bp}\selectfont\color{cgreen}}{Authors}
\coverline{613.7}{\arimo\fontsize{9bp}{11bp}\selectfont\color{cname}}{\href{https://chainit.com/about-us/}{Jeremy Blackburn}, Chief Executive Officer}
\coverline{624.5}{\arimo\fontsize{9bp}{11bp}\selectfont\color{cname}}{\href{https://chainit.com/about-us/}{Tim Hines}, Chief Product Officer}
\coverline{635.3}{\arimo\fontsize{9bp}{11bp}\selectfont\color{cname}}{\href{https://chainit.com/about-us/}{Matthew Koepp}, Chief Technology Officer}
\coverline{646.1}{\arimo\fontsize{9bp}{11bp}\selectfont\color{cname}}{\href{https://chainit.com/about-us/}{Russell Lessard}, Chief Compliance Officer}
\coverline{656.9}{\arimo\fontsize{9bp}{11bp}\selectfont\color{cname}}{\href{https://chainit.com/about-us/}{Jason Patrick}, Chief Commercial Officer}
\null\pagetop\color{body}
\vgap{-15.12}
\hbookmark{0}{Abstract}
\fi
\iflatexml\else{\carlito\bfseries\fontsize{18bp}{21.6bp}\selectfont\color{cgreen}Abstract\par}\vgap{9.53}\fi
\begin{abstract}
AI agents can now find products, compare terms and initiate payments for the businesses they serve, but a valid signature or API request does not establish that an agent acted within authority a verified person or organization gave it, against current compliance evidence and the exact terms approved. \href{https://chainit.com/white-paper-chainit-agentic-complete-commerce/}{ChainIT Agentic Complete Commerce} applies the ChainIT \href{https://chainit.com/white-papers/}{Transaction Truth} Architecture to commerce initiated, proposed or coordinated by AI agents acting for verified principals. It separates what an agent is from what it may do, and permission to propose from authority to execute. An Agent Subject Profile identifies the registered workload and its key hierarchy; an Authority Resolution \href{https://www.pactvera.com/}{Pactvera} (ARP) and an Agent Authority \href{https://chainit.com/product/data-tokenization/}{VDT} bound the delegation by purpose, counterparties, transaction class, value and period; a Session Authorization Credential permits proposals but not payment; and only a short-lived, single-use Execution Authorization Credential, issued after a final Allow and an atomic reservation against shared limits, allows one exact transaction to be submitted through a qualified adapter. Proposals outside the agent\textquotesingle{}s limits can be routed to independent human approvers without expanding the standing grant, material changes require a new decision, and uncertain submissions are reconciled before any retry. Lifecycle records are appended, never rewritten, and sealed by \href{https://chainit.com/}{Valitorum} at a defined terminal state. The paper extends these controls from payment to the wider commercial lifecycle, presents the ChainIT Agentic \href{https://chainit.com/insights/chainit-launches-provable-authority-as-u-s-generative-ai-enabled-fraud-losses-are-projected-to-reach-40-billion-by-2027/}{Authority Protocol} (CAAP) and the proposed ChainIT Agentic Payment Protocol (CAPP), illustrates the control sequence with a worked procurement example, and separates published architecture, proposed additions, required adversarial tests and deployment governance from claims of operational availability.
\end{abstract}
\iflatexml\else\vgap{6.47}\fi

\iflatexml\else\vgap{6.47}\fi
{\iflatexml\else\color{cgray}\fi This paper was first released as a ChainIT white paper (CIT-AC-EWP-1.4, November 24, 2026). The companion papers, \emph{Provable Authority}~[1] (arXiv:\href{https://arxiv.org/abs/2610.22899}{2610.22899}), \emph{Provable Compliance}~[2] (arXiv:\href{https://arxiv.org/abs/2610.22913}{2610.22913}) and \emph{Transaction Truth}~[3] (arXiv:\href{https://arxiv.org/abs/2611.24659}{2611.24659}), and other ChainIT white papers are listed at \url{https://chainit.com/white-papers/}.\par}

\pagetop
\vgap{5.52}
\section*{Executive summary}
\vgap{9.52}
{\fontsize{11bp}{14.240bp}\selectfont AI agents can now find products, compare terms and initiate payments for the businesses they\nl serve. Most organizations can tell whether an agent\textquotesingle{}s request is technically valid. Few can prove,\nl at the moment a payment or agreement executes, that the agent acted within authority a\nl verified person or business gave it, against current compliance evidence and the exact terms\nl approved. \href{https://chainit.com/white-paper-chainit-agentic-complete-commerce/}{ChainIT Agentic Complete Commerce} closes that gap. The agent proposes. ChainIT\nl verifies the person and organization behind it, checks the delegation, confirms compliance,\nl approves only the exact transaction, and keeps an immutable, append-only record of the result.\par}
\vgap{27.29}
{\fontsize{11bp}{14.230bp}\selectfont\bfseries An agent is a subject of authority, not a source of it.\par}
\vgap{6.64}
{\fontsize{11bp}{14.240bp}\selectfont \href{https://chainit.com/white-paper-chainit-agentic-complete-commerce/}{ChainIT Agentic Complete Commerce} applies the ChainIT \href{https://chainit.com/white-papers/}{Transaction Truth} Architecture to\nl commerce initiated, proposed, or coordinated by AI agents acting for verified principals. It\nl separates what an agent is from what it may do, and separates permission to propose from\nl authority to execute. It does not require a separate or weaker authority model. [1-4]\par}
\vgap{6.36}
{\fontsize{11bp}{14.280bp}\selectfont A software agent can produce a valid signature or API request while acting outside its delegated\nl purpose, after its sponsor\textquotesingle{}s authority has changed, against stale evidence, beyond an aggregate\nl budget, or on terms different from those approved. Cryptographic validity establishes that the\nl relevant cryptographic checks passed. It does not, by itself, establish business authority,\nl permitted purpose, current compliance, or successful commercial performance.\par}
\vgap{6.39}
{\fontsize{11bp}{14.250bp}\selectfont ChainIT answers each of those questions with a separate control. It verifies the identity of the\nl individual and the organization behind the agent. It limits what the agent may do through a\nl delegation of authority called an Authority Resolution \href{https://www.pactvera.com/}{Pactvera} (ARP). It confirms that the\nl compliance evidence is current and fits the purpose of the transaction. It applies fixed rules that\nl reach the same decision every time on the same facts. It approves only the exact transaction\nl presented. It reserves the transaction amount against the agent\textquotesingle{}s limit before the transaction\nl proceeds, so the same capacity cannot be used twice. It allows the transaction to be carried out\nl only through a qualified channel. It keeps a permanent record that can be added to but never\nl changed.\par}
\vgap{11.90}
{\fontsize{11bp}{14.256bp}\selectfont The organization sets limits on the transactions an agent may complete without a person\textquotesingle{}s\nl approval. When a proposed transaction is within those limits, the agent proposes it and ChainIT\textquotesingle{}s\nl rule-based controls decide whether to approve it. No person needs to be involved in the\nl ordinary case. When a proposed transaction exceeds those limits, it may be sent to a person with\nl separate authority to decide, but only if the organization\textquotesingle{}s policy allows that. If policy prohibits\nl an action, no one can approve it, including a human reviewer. [1, 2]\par}
\vgap{11.88}
{\fontsize{11bp}{14.280bp}\selectfont Section 3 follows one illustrative company. Acme\textquotesingle{}s finance director lets a registered procurement\nl agent pay approved cloud-services vendors up to \$5,000 per transaction and \$25,000 per\nl month.\par}
\vgap{7.92}
{\fontsize{11bp}{13.200bp}\selectfont\leftskip=36bp \bul A \$3,800 invoice from an established vendor is paid without anyone touching it.\par}
\pagetop
\vgap{-13.92}
{\fontsize{11bp}{14.160bp}\selectfont\leftskip=36bp \bul Two \$4,000 invoices arrive when only \$5,000 of the month\textquotesingle{}s budget remains. One is\nl paid; the other stops, because the budget is reserved before money moves.\par}
\vgap{0.48}
{\fontsize{11bp}{14.160bp}\selectfont\leftskip=36bp \bul A \$50,000 payment to a new vendor goes to the finance director and a second approver,\nl who approve that exact payment. The agent\textquotesingle{}s own limits do not change.\par}
\vgap{0.24}
{\fontsize{11bp}{14.160bp}\selectfont\leftskip=36bp \bul If the vendor\textquotesingle{}s bank account changes after approval, the earlier approval no longer\nl applies and the payment needs a new decision.\par}
\vgap{12.17}
{\fontsize{11bp}{14.230bp}\selectfont\bfseries Complete Commerce extends the scope beyond payment.\par}
\vgap{11.90}
{\fontsize{11bp}{14.256bp}\selectfont A transaction begins when an agent finds a product or a seller, and the person or business the\nl agent acts for decides to buy. ChainIT then takes the transaction through each remaining step. It\nl verifies both parties. It confirms that the agent\textquotesingle{}s authority is current. It applies the compliance\nl requirements that govern the transaction. The parties enter into a commercial \href{https://www.pactvera.com/}{Pactvera} that\nl states what each side will give the other. Payment is made and settled, the goods or services are\nl delivered, and each step is recorded.\par}
\vgap{11.92}
{\fontsize{11bp}{14.240bp}\selectfont A payment authorization does not automatically authorize an agreement amendment, a goods\nl release, or a refund. Each consequential action is evaluated within its own scope. Nonpayment\nl execution extensions described here are proposed application profiles, not changes to the\nl controlling payment protocol. [3, 4, 8, 9]\par}
\vgap{6.65}
{\fontsize{11bp}{14.229bp}\selectfont The Agent Subject Profile establishes the registered workload, its key hierarchy, and the\nl sovereignty boundary. \ The Agent Authority \href{https://chainit.com/product/data-tokenization/}{VDT} records the authority that the principal has\nl given the agent and the limits on that authority. The principal must be a person or business that\nl has the power to grant it. \ A Session Authorization Credential (SAC) allows the agent to propose\nl transactions and to communicate with ChainIT\textquotesingle{}s systems. It does not allow the agent to send a\nl payment. Only an Execution Authorization Credential (EAC) allows a payment to be sent, and\nl each EAC is issued for one specific transaction. The AI model does not receive unrestricted\nl payment credentials, custody keys, or the ability to authorize itself. [1]\par}
\vgap{6.64}
{\fontsize{11bp}{14.240bp}\selectfont For agentic commerce, these controls are presented through two protocols. The {\bfseries ChainIT Agentic}\nl {\bfseries \href{https://chainit.com/insights/chainit-launches-provable-authority-as-u-s-generative-ai-enabled-fraud-losses-are-projected-to-reach-40-billion-by-2027/}{Authority Protocol} (CAAP)} lets a relying party confirm that an agent holds delegated authority\nl and that the individual and, where applicable, the organization behind it are in compliance. The\nl {\bfseries ChainIT Agentic Payment Protocol (CAPP)} carries the authorized payment within those limits,\nl with the commercial \href{https://www.pactvera.com/}{Pactvera} settling through \href{https://chainit.com/product/digital-pay/}{ChainIT Pay}. CAAP can also work alongside a\nl seller’s existing x402 payment flow. Section 5.3 maps both protocols to this architecture, and\nl Section 6.1 states their status.\par}
\vgap{11.90}
{\fontsize{11bp}{14.256bp}\selectfont \lsp The objective is to let agents act on their own within set limits, and to keep a record complete\nl enough to show afterward what was done, who authorized it, and why it was approved. \ The\nl same core rules apply to every kind of actor that can hold authority: an individual, a group, an\nl organization acting through an authorized representative, or a software agent. Other\nl requirements can differ by kind of actor. These are the level of proof required, the tools the\nl actor may use, the risk limits, and the monitoring.\par}
\vgap{11.88}
{\fontsize{11bp}{14.280bp}\selectfont Whether a capability exists and whether it has been tested are separate questions. Sections 4\nl and 6 identify which parts of the architecture ChainIT has published, which parts depend on how\pgbreak\nl a particular customer or partner deploys the system, and which parts are proposed\nl improvements. Those sections also state the evidence ChainIT must have before it claims that a\nl capability works in live use.\par}
\vgap{11.92}
{\fontsize{11bp}{14.240bp}\selectfont {\bfseries Commercial proposition:} Let agents perform useful work inside verified authority, require\nl independent approval where permitted and necessary, \ confirm, immediately before an action is\nl carried out, that it is exactly the action that was approved, and preserve evidence of both the\nl decision and the outcome.\par}
\pagetop
\vgap{-15.12}
\section*{1 - The Agentic Commerce Problem}
\vgap{9.52}
{\fontsize{11bp}{14.240bp}\selectfont AI agents are moving from answering questions to taking actions. Gartner expects agentic AI in\nl 33\% of enterprise software applications by 2028, up from less than 1\% in 2024, and at least 15\%\nl of day-to-day work decisions to be made autonomously. [21] Each of those actions runs on\nl authority someone delegated, and the early failures show where that authority breaks.\par}
\vgap{6.38}
{\fontsize{11bp}{14.256bp}\selectfont In July 2025, an AI coding agent deleted SaaStr\textquotesingle{}s live production database, which held records on\nl more than 1,200 executives and 1,190 companies, during a code freeze and against explicit\nl instructions. [22] The agent had the access to do it; nothing checked whether it had the\nl authority. In August 2025, attackers used access tokens stolen from Drift, an AI chat agent built\nl into Salesloft, to reach the Salesforce environments of hundreds of companies. [23] Each\nl company had granted access to one vendor\textquotesingle{}s agent, and someone else exercised it.\par}
\vgap{6.67}
{\fontsize{11bp}{14.208bp}\selectfont Neither failure required a broken login. Both involved a valid credential used outside the\nl authority behind it. In commerce, the same gap moves money, binds agreements and changes\nl payout accounts. ChainIT\textquotesingle{}s companion executive paper, {\itshape \href{https://chainit.com/the-authority-gap-no-c-suite-owner/}{The Authority Gap Has No C-Suite Owner}},\nl explains why that gap reaches the board and sets out five questions an organization should\nl answer before any action executes. [24] This paper describes the controls that answer them for\nl AI-initiated commerce.\par}
\vgap{30.88}
\hbs{16.400}
\subsection*{1.1 Authentication is not portable authority}
\vgap{5.88}
{\fontsize{11bp}{14.280bp}\selectfont Banks and enterprises already use entitlements, transaction limits, maker-checker controls,\nl screening, and device authentication. ChainIT\textquotesingle{}s proposition is not that those controls are absent.\nl Rather, we propose to connect them into portable, transaction-bound evidence that identifies\nl the principal, acting subject, current delegation parameters, applicable policy and evidence,\nl available principal and agent capacity, and exact authorized instruction. [1, 2]\par}
\vgap{6.39}
{\fontsize{11bp}{14.247bp}\selectfont \lsp Authentication proves only that a person or agent holds a valid credential, such as a password, a\nl registered device, or a cryptographic key. It does not prove that the person or agent has\nl authority to act for the organization. An agent can hold valid authority and still be required to\nl wait. ChainIT may hold a transaction until the compliance evidence is brought up to date or until\nl a person reviews it. In the same way, an agent that is properly signed in and permitted to operate\nl may still be barred from paying a particular payee. A signed grant does not establish current non-\nlh revocation without an acceptable status check. When several requests draw on the same budget\nl or the same overall limit, two of them can arrive at the same moment. If each is checked\nl separately against the same remaining balance, both can be approved, and together they can\nl exceed the limit. To prevent this, ChainIT must check the remaining balance and set the amount\nl aside in a single step that no other request can interrupt, or it must process the requests one at a\nl time.\par}
\pagetop
\vgap{-15.20}
\hbs{16.400}
\subsection*{1.2 Common invariants, subject-specific risks}
\vgap{5.90}
{\fontsize{11bp}{14.256bp}\selectfont Agent initiation can reduce or remove routine human observation of an unfamiliar payee, altered\nl account, or unexpected instruction. \ When an agent starts a transaction, a person may never see\nl it. Someone who would have noticed an unfamiliar payee, a changed account number, or an\nl unexpected instruction no longer has the chance to notice. Agents also bring risks of their own.\nl A tool or data source the agent relies on can return false information. Text the agent reads, such\nl as a web page or a document, can contain hidden instructions that the agent then follows (this is\nl called indirect prompt injection). Another agent it deals with can be compromised. An agent can\nl also repeat a mistaken action many times before anyone catches it. The Open Worldwide\nl Application Security Project (OWASP) identifies three causes of this kind of failure: giving an\nl agent more functions than it needs, more permissions than it needs, or more freedom to act\nl without approval than it needs. [13]\par}
\vgap{6.38}
{\fontsize{11bp}{14.263bp}\selectfont The execution invariants remain subject-neutral; the required evidence, registered tools, risk\nl thresholds, assurance, and monitoring do not have to be identical. A compromised but correctly\nl authenticated agent may still propose harmful actions inside an overly broad grant. \ For these\nl reasons, several protections remain necessary. The authority given to an agent should be no\nl broader than its task requires. Each transaction should be checked for a legitimate business\nl purpose. The number and total dollar amount of transactions in a given period should be limited.\nl The agent\textquotesingle{}s activity should be monitored. Finally, the systems that carry out a transaction after\nl the agent proposes it should apply their own checks and should not rely on the agent.\par}
\vgap{30.88}
\hbs{16.400}
\subsection*{1.3 What scoped credentials do and do not establish}
\vgap{5.92}
{\fontsize{11bp}{14.240bp}\selectfont Scoped API credentials and OAuth can restrict technical access. \ Two existing technical\nl standards address parts of this problem. Both are extensions to OAuth, a widely used standard\nl that lets software act for a user with limited permissions. The first, Rich Authorization Requests\nl (RAR), lets a permission state specific details, such as the type of transaction, the amount, and\nl the payee. The second, Demonstrating Proof of Possession (DPoP), ties a permission to a\nl cryptographic key held by the software that received it. A stolen permission cannot then be used\nl by anyone else, and a captured request is harder to send a second time. Both standards are\nl useful, but neither replaces the other controls described in this paper. In particular, DPoP\nl confirms who sent a request and where it was sent. It does not confirm what the request says,\nl such as the amount or the payee. [10, 11] \ \ What sets ChainIT apart is that it connects these\nl controls into a single sequence. ChainIT verifies that the principal has the authority it is\nl delegating. It confirms that the compliance evidence is up to date and that policy permits the\nl transaction. It checks the transaction against the total limits shared by all of the principal\textquotesingle{}s\nl agents. It approves only the exact transaction presented. It confirms, immediately before the\nl transaction is carried out, that it is exactly the transaction that was approved. It keeps a record of\nl every step that an outside party can verify.\par}
\vgap{6.72}
{\fontsize{11bp}{14.160bp}\selectfont These controls are applied by systems that are separate from the agent. The agent cannot\nl override them, and the agent\textquotesingle{}s own software does not apply them. The controls are themselves\nl software, and ChainIT does not claim otherwise.\par}
\pagetop
\vgap{-15.12}
\section*{2 - The ChainIT Agent Control Model}
\vgap{9.53}
{\fontsize{11bp}{14.230bp}\selectfont Each of the five questions maps to a control described in this section and the next.\par}
\tabgap{30.72}
\begin{acctab}{0.00}{12.960}{0.12}{}{24313A}
\trow{31.92}{4F6228}{\tcf{136.32}{\color[HTML]{FFFFFF} Question}\tc{279.84}{\color[HTML]{FFFFFF} ChainIT control}\tc{51.84}{\color[HTML]{FFFFFF} Section}}
\trow{32.40}{F2F2F2}{\tcf{136.32}{\bfseries 1. Who is acting?}\tc{279.84}{ChainIT ID and \href{https://chainit.com/product/business-verification/}{Org ID} verify the principal; the Agent Subject\nl Profile identifies the registered agent}\tc{51.84}{2.1, 2.2}}
\trow{32.40}{FFFFFF}{\tcf{136.32}{\bfseries 2. For what purpose?}\tc{279.84}{The ARP and Agent Authority \href{https://chainit.com/product/data-tokenization/}{VDT} bound the grant by\nl purpose, counterparties and transaction class}\tc{51.84}{2.3}}
\trow{45.36}{F2F2F2}{\tcf{136.32}{\bfseries 3. Within which limits and\nl legal requirements?}\tc{279.84}{Value and aggregate limits enforced by the reservation\nl ledger; current compliance evidence from the Compliance\nl Protocol}\tc{51.84}{2.4, 2.6,\nl 3.4}}
\trow{32.40}{FFFFFF}{\tcf{136.32}{\bfseries 4. During which period?}\tc{279.84}{Effective dates, expiry, freshness bounds and revocation,\nl resolved at the moment of reliance}\tc{51.84}{2.3, 2.6}}
\trow{32.40}{F2F2F2}{\tcf{136.32}{\bfseries 5. How do we prove it?}\tc{279.84}{The exact-transaction digest, lifecycle \href{https://chainit.com/product/data-tokenization/}{VDTs} and the\nl evidence graph sealed by Valitorum}\tc{51.84}{2.6, 4.1}}
\end{acctab}
\vgap{20.80}
\hbs{16.400}
\subsection*{2.1 Principal verification, workload verification, and the sovereignty boundary}
\vgap{5.90}
{\fontsize{11bp}{14.256bp}\selectfont A relying party needs evidence both that the request comes from the registered workload and\nl that a currently authorized principal supports the requested action. \ Two separate things must be\nl verified: what the agent is, and what the agent is permitted to do. An agent that ChainIT\nl recognizes may attempt something its delegation does not cover. A valid delegation may be\nl presented by software that is not registered with ChainIT or that has been compromised. Passing\nl one check is not enough; a transaction can proceed only when both are satisfied. [1]\par}
\vgap{6.64}
{\fontsize{11bp}{14.240bp}\selectfont The sovereignty boundary separates reasoning and proposal from final authorization and\nl protected execution. The agent may gather evidence, compare terms, and prepare a request.\nl Deterministic services resolve identity, authority, policy, evidence, status, capacity, and approvals\nl before a qualified adapter accepts an execution credential. The boundary is effective only where\nl direct APIs, operator paths, queues, recovery functions, and custody interfaces cannot bypass it.\nl Where ChainIT only records decisions and does not control whether a transaction is carried out,\nl ChainIT does not claim to prevent unapproved transactions.\par}
\pagetop
\tabgap{-10.80}
\accfig{0.00}{467.96}{313.35}
\vgap{37.93}
\hbs{16.400}
\subsection*{2.2 What the agent is: the Agent Subject Profile}
\vgap{13.20}
{\fontsize{11bp}{14.160bp}\selectfont \lsp Every agent that is permitted to act without a person\textquotesingle{}s approval has a permanent identifier. The\nl identifier stays the same when the agent\textquotesingle{}s software is updated. Each agent also has a registration\nl record, called the Agent Registration \href{https://chainit.com/product/data-tokenization/}{VDT}. A new version of the record is issued whenever its\nl contents change. The record states:\par}
\vgap{13.44}
{\fontsize{11bp}{13.200bp}\selectfont\leftskip=36bp \bul the organization the agent belongs to;\par}
\vgap{-0.00}
{\fontsize{11bp}{13.200bp}\selectfont\leftskip=36bp \bul the person or entity responsible for the agent;\par}
\vgap{0.24}
{\fontsize{11bp}{13.200bp}\selectfont\leftskip=36bp \bul the customer account under which the agent operates;\par}
\vgap{0.24}
{\fontsize{11bp}{13.200bp}\selectfont\leftskip=36bp \bul the installation where the agent runs;\par}
\vgap{0.24}
{\fontsize{11bp}{13.200bp}\selectfont\leftskip=36bp \bul the software the agent consists of, including its version;\par}
\vgap{0.24}
{\fontsize{11bp}{13.200bp}\selectfont\leftskip=36bp \bul the tools and systems the agent is permitted to use;\par}
\vgap{0.24}
{\fontsize{11bp}{13.200bp}\selectfont\leftskip=36bp \bul the agent\textquotesingle{}s risk classification;\par}
\vgap{0.00}
{\fontsize{11bp}{13.200bp}\selectfont\leftskip=36bp \bul the method used to confirm that the agent\textquotesingle{}s software is genuine and unaltered;\par}
\vgap{0.24}
{\fontsize{11bp}{13.200bp}\selectfont\leftskip=36bp \bul the agent\textquotesingle{}s public cryptographic key, which others use to confirm that a request came\nl from the agent; and\par}
\vgap{0.24}
{\fontsize{11bp}{13.200bp}\selectfont\leftskip=36bp \bul where to check whether the registration is still active.\par}
\vgap{11.04}
{\fontsize{11bp}{14.160bp}\selectfont Each agent has a long-term cryptographic key, which can be replaced periodically. The agent\nl uses that key to authorize a temporary key for each session, and the temporary key expires\pgbreak\nl when the session ends. The agent\textquotesingle{}s credentials (the SAC, the proof attached to each request, and\nl the EAC) are tied to the agent\textquotesingle{}s keys, so that no other party can use them. [1]\par}
\vgap{12.17}
{\fontsize{11bp}{14.229bp}\selectfont \lsp An agent\textquotesingle{}s cryptographic keys can be protected by specialized hardware or services: a Trusted\nl Platform Module (TPM), a Trusted Execution Environment (TEE), a Key Management Service\nl (KMS), or a Hardware Security Module (HSM). Some of these can also help confirm that the\nl agent\textquotesingle{}s software is genuine and unaltered. How much protection any of them provides depends\nl on how it is actually set up. Protecting a key also proves nothing about the agent\textquotesingle{}s judgment; a\nl well-protected agent can still misunderstand what the business wanted it to do. Finally, the\nl agent\textquotesingle{}s permanent identifier makes it possible to trace the agent\textquotesingle{}s history when its key is\nl replaced. It does not mean that a replaced key remains valid.\par}
\vgap{27.29}
{\fontsize{11bp}{14.230bp}\selectfont\bfseries\color[HTML]{000000}\leftskip=36bp Proposed deployment strengthening:\par}
\vgap{11.88}
{\fontsize{11bp}{14.280bp}\selectfont\leftskip=36bp ChainIT proposes the following improvement for deployments. When there is a material\nl change to an agent\textquotesingle{}s AI model, software, tools, or settings, the change should be\nl recorded in the agent\textquotesingle{}s registration record. The agent should then be checked again, in\nl the manner the organization\textquotesingle{}s policy specifies, before it resumes any activity that has\nl legal or financial effect.\par}
\vgap{11.88}
{\fontsize{11bp}{14.280bp}\selectfont\leftskip=36bp Many agents use an AI model that an outside provider operates. In that case, ChainIT\nl may not be able to prove which model is running or that it has not been altered. ChainIT\nl should not claim more about such a model than the available evidence supports.\par}
\vgap{11.88}
{\fontsize{11bp}{14.280bp}\selectfont\leftskip=36bp Verifying a person and verifying an agent are different things. A person may be verified\nl by biometrics, such as a face or a fingerprint. An agent that presents that person\textquotesingle{}s\nl delegation has not itself been verified to that standard.\par}
\vgap{36.40}
\hbs{16.400}
\subsection*{2.3 What the agent may do: authority under the ARP}
\vgap{13.15}
{\fontsize{11bp}{14.208bp}\selectfont \lsp The ARP is the organization\textquotesingle{}s official record of who has authority to do what. Each change to\nl the ARP produces a new version. A principal who holds authority under the ARP may delegate\nl part of that authority to a registered agent. The delegation must be narrower than the principal\textquotesingle{}s\nl own authority. It can be limited by purpose, by the parties the agent may deal with, by type of\nl transaction, by payment method, by dollar amount, by time period, by conditions that require\nl additional approval, and by whether the agent may delegate further.\par}
\vgap{11.88}
{\fontsize{11bp}{14.280bp}\selectfont The Agent Authority \href{https://chainit.com/product/data-tokenization/}{VDT} is a permanent record that the delegation was made. It is not proof\nl that the delegation is still in effect, and holding it does not entitle anyone to act. Each time a\nl party relies on the delegation, its current validity is checked. That check looks at the current\nl ARP, at whether the delegation has been suspended or revoked, and at whether that information\nl is recent enough to rely on. [1, 2]\par}
\pagetop
\vgap{-14.24}
{\fontsize{11bp}{14.240bp}\selectfont \lsp Three things about an agent are evaluated together: whether the agent is registered, which\nl systems the agent is technically able to reach, and what authority has been delegated to it.\nl Registering an agent does not give it any authority. Passing compliance checks does not expand\nl the authority the agent has.\par}
\vgap{11.88}
{\fontsize{11bp}{14.280bp}\selectfont An agent may also be permitted to send a proposal that exceeds its own authority to a person\nl for decision. That permission is defined separately from the agent\textquotesingle{}s authority to act, and it does\nl not allow the agent to carry out the proposal itself.\par}
\vgap{11.88}
{\fontsize{11bp}{14.280bp}\selectfont An agent may not delegate its authority to another agent unless its own delegation expressly\nl allows that. If it does delegate, the second agent\textquotesingle{}s authority cannot be greater than the first\nl agent\textquotesingle{}s.\par}
\vgap{12.19}
{\fontsize{11bp}{14.208bp}\selectfont The ARP is designed for organizations. An individual who is dealing with personal money or\nl property does not need one. That individual\textquotesingle{}s authority comes from owning the asset, or from a\nl valid delegation by the person who owns it. ChainIT does not apply the organizational ARP to\nl consumers by default. The example in Section 3 involves an organization, so it uses an ARP. A\nl deployment in which agents act for consumers must separately specify who the principal is and\nl how the principal delegates authority to the agent. [3, 4]\par}
\vgap{37.36}
\hbs{16.400}
\subsection*{2.4 Credential separation: proposing is not committing}
\tabgap{16.80}
\begin{acctab}{-1.20}{12.480}{3.42}{\carlito}{202934}
\trule{470.40}
\trow{22.08}{4F6228}{\tcf{88.32}{\carlito\bfseries\color[HTML]{FFFFFF} Artifact}\tc{178.80}{\carlito\bfseries\color[HTML]{FFFFFF} Permitted role}\tc{203.28}{\carlito\bfseries\color[HTML]{FFFFFF} Boundary}}
\trule{470.40}
\trow{47.04}{FFFFFF}{\tcf{88.32}{\carlito SAC}\tc{178.80}{\carlito Defined proposals, evidence retrieval,\nl and API activity following final session\nl Allow.}\tc{203.28}{\carlito Not payment authority; rail adapters reject it\nl for commit.}}
\trule{470.40}
\trow{48.00}{FFFFFF}{\tcf{88.32}{\carlito Transaction Policy\nl Decision VDT}\tc{178.80}{\carlito Records the exact digest, policy,\nl evidence, risk tier, disposition, and\nl required controls.}\tc{203.28}{\carlito A recorded decision is not a reusable execution\nl credential. Required controls must resolve to\nl final Allow.}}
\trule{470.40}
\trow{58.80}{FFFFFF}{\tcf{88.32}{\carlito EAC}\tc{178.80}{\carlito One exact payment for one audience,\nl bound to the authorized subject/session,\nl digest, reservation, status, and\nl expiration.}\tc{203.28}{\carlito Short-lived and single-use; validated and\nl consumed at the governed commit boundary.}}
\trule{470.40}
\end{acctab}
\vgap{34.98}
{\fontsize{11bp}{14.220bp}\selectfont The Compliance Protocol is designed to produce a Compliance Decision Permit. The Permit is a\nl signed statement of the compliance result, and it is valid only for a limited time. Section 6.1\nl classifies the Permit as a proposed control. The Permit is one of several inputs to the Authority\nl Protocol. A Permit that says \textquotedbl{}Allow\textquotedbl{} means only that the compliance check was passed. It does\nl not mean that the agent may begin a session or make a payment.\par}
\pagetop
\vgap{-14.26}
{\fontsize{11bp}{14.256bp}\selectfont Two components produce the compliance result. The Business Rules Engine (BRE) applies fixed\nl rules and returns a set of individual findings, each with a code stating the reason for it. The\nl Workflow Engine then combines those findings into an overall outcome, such as Allow, Hold, or\nl Review, and assigns a risk level where one applies. Each organization configures how its own\nl Workflow Engine does this. Only the complete \href{https://chainit.com/insights/chainit-launches-provable-authority-as-u-s-generative-ai-enabled-fraud-losses-are-projected-to-reach-40-billion-by-2027/}{Authority Protocol}, which considers the Permit\nl together with the other inputs, decides whether a session or a transaction may proceed. [1, 2]\par}
\vgap{37.12}
\hbs{16.400}
\subsection*{2.5 The autonomous band and the step-up boundary}
\vgap{6.16}
{\fontsize{11bp}{14.240bp}\selectfont Inside the grant, the agent proposes and deterministic controls may permit execution without a\nl fresh human approval for each transaction. A new payee, changed destination, higher value,\nl different rail, or material evidence change can trigger additional controls under the selected\nl policy. When a proposed transaction exceeds the limits on what the agent may complete without\nl a person\textquotesingle{}s approval, the agent may send it to a person for decision only if two conditions are\nl met. The agent must have been given permission to send proposals of that kind, and the\nl organization\textquotesingle{}s policy must allow it. [1]\par}
\vgap{11.92}
{\fontsize{11bp}{14.240bp}\selectfont \lsp The person who approves a transaction must personally hold authority to approve that exact\nl transaction. Where the organization requires a minimum number of approvers, or requires that\nl the person who approves be different from the person who requested, those requirements must\nl also be met.\par}
\vgap{12.24}
{\fontsize{11bp}{14.160bp}\selectfont An approval applies only to the transaction that was approved. It does not increase the agent\textquotesingle{}s\nl authority for later transactions. An approval also cannot do any of the following:\par}
\vgap{13.20}
{\fontsize{11bp}{13.200bp}\selectfont\leftskip=36bp \bul permit a transaction that policy prohibits;\par}
\vgap{0.24}
{\fontsize{11bp}{13.200bp}\selectfont\leftskip=36bp \bul correct a signature that fails verification, or transaction details that do not match what\nl was presented for approval;\par}
\vgap{0.24}
{\fontsize{11bp}{13.200bp}\selectfont\leftskip=36bp \bul make up for authority the approver does not have; or\par}
\vgap{0.24}
{\fontsize{11bp}{13.200bp}\selectfont\leftskip=36bp \bul treat a question the evidence has not answered as though it had been answered\nl favorably.\par}
\vgap{11.04}
{\fontsize{11bp}{14.160bp}\selectfont A transaction with a status of Review, Hold, Reject, Prohibit, or Stale/Unknown cannot proceed.\nl It keeps that status until the required process produces a new decision. [1, 2]\par}
\vgap{38.56}
\hbs{16.400}
\subsection*{2.6 One control sequence, with checks repeated before the transaction is carried out}
\vgap{13.13}
{\fontsize{11bp}{14.230bp}\selectfont Every transaction goes through the same steps, in this order:\par}
\vgap{12.96}
{\fontsize{11bp}{13.200bp}\selectfont\leftskip=36bp \hangnum 1. Confirm the identity of the party making the request.\par}
\vgap{0.00}
{\fontsize{11bp}{13.200bp}\selectfont\leftskip=36bp \hangnum 2. Determine what authority that party holds, and confirm that the compliance evidence is\nl up to date.\par}
\vgap{-0.00}
{\fontsize{11bp}{13.200bp}\selectfont\leftskip=36bp \hangnum 3. Put the transaction into a standard form, so that every system evaluates exactly the same\nl details.\par}
\pagetop
\vgap{-13.20}
{\fontsize{11bp}{13.200bp}\selectfont\leftskip=36bp \hangnum 4. Apply the organization\textquotesingle{}s policy to the transaction.\par}
\vgap{0.00}
{\fontsize{11bp}{13.200bp}\selectfont\leftskip=36bp \hangnum 5. Complete any additional checks and obtain any approvals that policy requires.\par}
\vgap{0.00}
{\fontsize{11bp}{13.200bp}\selectfont\leftskip=36bp \hangnum 6. Evaluate the transaction again and reach a final decision of Allow.\par}
\vgap{-0.00}
{\fontsize{11bp}{13.200bp}\selectfont\leftskip=36bp \hangnum 7. Set aside the transaction amount against the applicable limit, in a single step that no other\nl request can interrupt.\par}
\vgap{-0.00}
{\fontsize{11bp}{13.200bp}\selectfont\leftskip=36bp \hangnum 8. Issue the EAC for that transaction.\par}
\vgap{-0.00}
{\fontsize{11bp}{13.200bp}\selectfont\leftskip=36bp \hangnum 9. Confirm, immediately before the transaction is carried out, that it is exactly the\nl transaction that was approved.\par}
\vgap{-0.00}
{\fontsize{11bp}{13.200bp}\selectfont\leftskip=36bp \hangnum 10. Send the transaction for processing.\par}
\vgap{0.00}
{\fontsize{11bp}{13.200bp}\selectfont\leftskip=36bp \hangnum 11. Compare the result reported by the payment network with what was authorized.\par}
\vgap{-0.00}
{\fontsize{11bp}{13.200bp}\selectfont\leftskip=36bp \hangnum 12. Seal the record of the transaction so that it cannot later be changed.\par}
\vgap{10.92}
{\fontsize{11bp}{14.280bp}\selectfont If any material detail of the transaction changes after a decision has been made, the earlier\nl decision no longer applies. The transaction must be evaluated again, and any approval that was\nl required must be obtained again. [1-4]\par}
\vgap{11.93}
{\fontsize{11bp}{14.230bp}\selectfont Immediately before a transaction is carried out, the following are checked again:\par}
\vgap{13.20}
{\fontsize{11bp}{13.200bp}\selectfont\leftskip=36bp \bul that the EAC is tied to the correct agent, session, and transaction;\par}
\vgap{0.24}
{\fontsize{11bp}{13.200bp}\selectfont\leftskip=36bp \bul that the EAC is being presented to the system it was issued for;\par}
\vgap{0.24}
{\fontsize{11bp}{13.200bp}\selectfont\leftskip=36bp \bul that the information showing the agent\textquotesingle{}s authority has not been revoked is recent\nl enough to rely on;\par}
\vgap{0.24}
{\fontsize{11bp}{13.200bp}\selectfont\leftskip=36bp \bul that the EAC has not expired;\par}
\vgap{0.24}
{\fontsize{11bp}{13.200bp}\selectfont\leftskip=36bp \bul that the amount set aside for the transaction is still in place; and\par}
\vgap{0.00}
{\fontsize{11bp}{13.200bp}\selectfont\leftskip=36bp \bul that the EAC has not already been used.\par}
\vgap{10.92}
{\fontsize{11bp}{14.280bp}\selectfont A decision that was valid earlier is not automatically valid at the time the transaction is carried\nl out, particularly if there has been a delay. The technical specification for each deployment must\nl therefore state four things: how much difference between system clocks is acceptable; how\nl recent the information from each source must be; what causes a decision or a credential to\nl become invalid; and what happens if the service that reports current status is unavailable.\par}
\vgap{11.88}
{\fontsize{11bp}{14.280bp}\selectfont Revoking an agent\textquotesingle{}s authority does not take effect everywhere at the same instant, and ChainIT\nl does not claim that it does. Each specification must state the maximum time a revocation can\nl take to reach every system that relies on it. [1, 5]\par}
\vgap{37.36}
\hbs{16.400}
\subsection*{2.7 Complete Commerce: govern the commercial lifecycle}
\vgap{6.00}
{\fontsize{11bp}{14.160bp}\selectfont\bfseries Discovery \accarrow{} Intent \accarrow{} Identity \accarrow{} Authority \accarrow{} Compliance \accarrow{} Agreement \accarrow{} Consideration \accarrow{}\nl Payment \accarrow{} Settlement \accarrow{} Fulfillment \accarrow{} Evidence\par}
\vgap{6.60}
{\fontsize{11bp}{14.280bp}\selectfont This is a coverage map, not a requirement that every transaction follow a single rigid order. A\nl deposit, staged delivery, or postpaid service can have different dependencies. The commercial\nl \href{https://www.pactvera.com/}{Pactvera} records those dependencies and links the required evidence. [3, 4, 8, 9]\par}
\pagetop
\tabgap{-10.32}
\begin{acctab}{-15.12}{12.480}{3.36}{\carlito}{202934}
\trule{498.24}
\trow{21.84}{4F6228}{\tcf{127.44}{\carlito\bfseries\color[HTML]{FFFFFF} Lifecycle stage}\tc{370.80}{\carlito\bfseries\color[HTML]{FFFFFF} Control question and evidence}}
\trule{498.24}
\trow{47.04}{FFFFFF}{\tcf{127.44}{\carlito Discovery and intent}\tc{370.80}{\carlito What does the buyer want: an asset, a service, or a result? Record the offer, where the\nl offer came from, the specific item offered, and the purpose for which the agent is\nl permitted to buy. Finding an offer is not the same as accepting it.}}
\trule{498.24}
\trow{34.32}{FFFFFF}{\tcf{127.44}{\carlito Parties and authority}\tc{370.80}{\carlito Who are the buyer, seller, payer, recipient, agents, and representatives? Verify each\nl relevant identity and its distinct authority or relationship.}}
\trule{498.24}
\trow{59.52}{FFFFFF}{\tcf{127.44}{\carlito Compliance and agreement}\tc{370.80}{\carlito Which current rules and evidence apply? \ Record the terms and conditions the parties\nl accepted, what each party will give the other, and the version of the commercial\nl \href{https://www.pactvera.com/}{Pactvera} that contains them. Tie that record to the transaction, so that every later step\nl is checked against exactly those terms.}}
\trule{498.24}
\trow{34.32}{FFFFFF}{\tcf{127.44}{\carlito Payment and settlement}\tc{370.80}{\carlito What exact obligation, destination, asset, rail, fees, and payout are authorized? Record\nl each economic leg and its actual outcome.}}
\trule{498.24}
\trow{47.04}{FFFFFF}{\tcf{127.44}{\carlito Fulfillment and acceptance}\tc{370.80}{\carlito Who may release, receive, inspect, or accept the goods or service? Preserve evidence\nl that the goods or services were delivered and accepted, including who delivered them\nl and who accepted them.}}
\trule{498.24}
\trow{46.32}{FFFFFF}{\tcf{127.44}{\carlito Exceptions and proof}\tc{370.80}{\carlito What remains open, failed, returned, or disputed? \ Keep the original record unchanged.\nl When an error must be corrected, or a transaction must be offset by a refund or similar\nl entry, add a new entry that refers to the original.}}
\trule{498.24}
\end{acctab}
\vgap{34.96}
{\fontsize{11bp}{14.240bp}\selectfont {\bfseries An ARP and a commercial \href{https://www.pactvera.com/}{Pactvera} serve different purposes.} The ARP establishes who may act\nl for an organization. The commercial Pactvera links the transaction\textquotesingle{}s terms, consideration,\nl conditions, actions, and outcomes. A valid grant does not establish that the goods were\nl delivered; an agreement does not establish that a payment settled. [1, 3, 9]\par}
\vgap{11.88}
{\fontsize{11bp}{14.280bp}\selectfont \lsp This paper proposes extending ChainIT\textquotesingle{}s controls to actions other than payment. Six of those\nl actions are each controlled separately: accepting an offer, amending an agreement, committing\nl inventory to an order, releasing goods, acknowledging receipt, and starting a refund.\par}
\vgap{11.92}
{\fontsize{11bp}{14.240bp}\selectfont Before any of these actions is put into use, its specification must state four things, and testing\nl must confirm them: exactly what the action applies to and which system carries it out; the\nl credential that authorizes it; how the system handles two requests that arrive at the same\nl moment; and the record that is kept.\par}
\vgap{12.24}
{\fontsize{11bp}{14.160bp}\selectfont An EAC issued for a payment authorizes only that payment. It cannot be used to authorize any of\nl these other actions.\par}
\vgap{37.36}
\hbs{16.400}
\subsection*{2.8 Counterparty privacy and evidence limits}
\vgap{6.00}
{\fontsize{11bp}{14.160bp}\selectfont Verification of the workload and its principal is different from verification of both commercial\nl counterparties. In a buyer-agent/seller-agent transaction, each side needs its own current\pgbreak\nl principal, role, scope, and evidence. A buyer\textquotesingle{}s authorization does not prove a seller\textquotesingle{}s authority to\nl accept terms or change a payout account. [1, 8]\par}
\vgap{6.65}
{\fontsize{11bp}{14.229bp}\selectfont Information is disclosed only to a specific recipient for a specific purpose, and the recipient\nl receives only what it needs for that purpose. \ A merchant may need proof that an agent is\nl authorized to make a particular kind of purchase. The merchant does not need the employee\textquotesingle{}s\nl biometric record or the full corporate resolution to get that proof. An institution that is\nl authorized to receive more, such as a bank, may require additional evidence of identity and of\nl the source of the information it is given. Limiting what is disclosed to one party does not excuse\nl a transaction from any legal requirement to identify the parties, keep records, or file reports. [2,\nl 4]\par}
\vgap{12.18}
{\fontsize{11bp}{14.220bp}\selectfont \lsp A zero-knowledge proof (ZKP) is a cryptographic method that lets one party prove that a\nl statement is true without revealing the information behind it. For example, a person can prove\nl that they are over 21 without revealing a date of birth. A signed statement that someone passed\nl or failed a check is not a zero-knowledge proof. It is the signer\textquotesingle{}s assertion, and its value depends\nl on trusting the signer.\par}
\vgap{11.88}
{\fontsize{11bp}{14.280bp}\selectfont Where a zero-knowledge proof is actually used, the following must be identified: the statement\nl being proved; who issued the proof and whom it is about; the transaction it relates to; how\nl recent it is; and how the recipient can verify it.\par}
\vgap{11.93}
{\fontsize{11bp}{14.230bp}\selectfont Evidence of a past fact does not authorize a present transaction.\par}
\vgap{12.16}
{\fontsize{11bp}{14.240bp}\selectfont Records must still be protected, access to them must still be controlled, and retention rules must\nl still be followed. Publishing only a cryptographic fingerprint of a record, or using a permanent\nl identifier in place of a name, does not remove the risk that information will be disclosed or that\nl separate transactions will be linked to the same person. [2, 4, 8]\par}
\pagetop
\vgap{-15.12}
\section*{3 - How an Agentic Transaction Executes}
\vgap{13.12}
\hbs{16.400}
\subsection*{3.1 Setup: a bounded delegation}
\vgap{5.91}
{\fontsize{11bp}{14.250bp}\selectfont Acme Corp verifies its organization through \href{https://chainit.com/product/business-verification/}{ChainIT Org ID}. Its governing body executes an ARP\nl granting Jane, the finance director, authority to approve vendor payments up to \$100,000 per\nl transaction, with a second authorized approver above \$25,000. Jane may delegate to a\nl registered procurement agent: approved cloud-services vendors only, up to \$5,000 per\nl transaction and \$25,000 per month, in U.S. dollars, with no redelegation authority. \ The ARP also\nl permits the agent to send two kinds of proposals to a person for decision: a payment that\nl exceeds the agent\textquotesingle{}s dollar limit, and a payment to a vendor that is not on the approved list. The\nl agent may not carry out either kind of proposal itself. The figures in this example are illustrations\nl only. They are not ChainIT\textquotesingle{}s default settings. [1, 2]3.2 Registration and delegation\par}
\vgap{11.92}
{\fontsize{11bp}{14.240bp}\selectfont \lsp The Agent Authority \href{https://chainit.com/product/data-tokenization/}{VDT} records the delegation. It identifies Jane as the principal, the version\nl of the ARP that gives her authority, the registered agent, the approved vendors, the dollar limits,\nl the currency, the period during which the delegation is in effect, and the rule that the agent may\nl not delegate further.\par}
\vgap{12.19}
{\fontsize{11bp}{14.208bp}\selectfont To begin work, the agent uses its long-term key to authorize a temporary key for the session.\nl The long-term key has already been confirmed as belonging to genuine, unaltered software. The\nl \href{https://chainit.com/insights/chainit-launches-provable-authority-as-u-s-generative-ai-enabled-fraud-losses-are-projected-to-reach-40-billion-by-2027/}{Authority Protocol} then decides whether the agent is eligible to begin the session, and that\nl decision is recorded in a Session Eligibility Decision \href{https://chainit.com/product/data-tokenization/}{VDT}. An SAC is issued only if the decision is\nl a final Allow. The SAC is tied to the agent\textquotesingle{}s key, so that no other party can use it, and it permits\nl only two activities: reviewing invoices and proposing payments.\par}
\vgap{12.24}
{\fontsize{11bp}{14.160bp}\selectfont The agent is never given unrestricted access to bank accounts, digital wallets, or payment\nl networks.\par}
\vgap{36.40}
\hbs{16.400}
\subsection*{3.3 A routine payment within the agent’s limits}
\vgap{13.14}
{\fontsize{11bp}{14.220bp}\selectfont \lsp The agent receives a \$3,800 invoice from an established vendor. The agent prepares the\nl payment in the standard form and signs the request with its key. The compliance evidence, the\nl agent\textquotesingle{}s authority, Acme\textquotesingle{}s policy, and the amount remaining under the agent\textquotesingle{}s limits are then\nl evaluated. The BRE returns its individual findings. Acme\textquotesingle{}s Workflow Engine combines them into\nl a final decision of Allow, and that decision is recorded in a Transaction Policy Decision \href{https://chainit.com/product/data-tokenization/}{VDT}. The\nl reservation ledger, which tracks how much of each limit has been used, sets aside \$3,800 in a\nl single step that no other request can interrupt. An EAC is then issued. It can be used only once,\nl and it is tied to the session, the exact transaction details, the amount set aside, the agent\textquotesingle{}s\nl current status, the system that is to receive it, and an expiration time. [1, 2]\par}
\vgap{11.88}
{\fontsize{11bp}{14.280bp}\selectfont The EAC goes to the qualified adapter, which is the component that connects ChainIT to the\nl payment network. The adapter does not rely on the agent\textquotesingle{}s version of the payment instruction. It\nl builds the instruction itself from the approved details and confirms that the two match. It\pgbreak\nl confirms that the required conditions are still met. It accepts the EAC, which cannot then be\nl used again. It records that the payment was sent and what the payment network reported.\par}
\vgap{12.16}
{\fontsize{11bp}{14.240bp}\selectfont The fact that the EAC was used does not prove that the payment settled or that the records\nl agree. Settlement and reconciliation are each shown by separate evidence that identifies its\nl source. When the record of the transaction is complete, \href{https://chainit.com/}{Valitorum} seals it so that it cannot be\nl changed. No person had to approve this transaction, because it was within the agent\textquotesingle{}s limits.\par}
\vgap{36.48}
\hbs{16.320}
\subsection*{3.4 Concurrency is controlled, not assumed away Simultaneous requests are handled one\texorpdfstring{\nl}{ }at a time}
\vgap{13.12}
{\fontsize{11bp}{14.240bp}\selectfont \lsp Later, the agent makes two proposals of \$4,000 each at the same moment. At that point, only\nl \$5,000 remains of the \$25,000 the agent may spend in the month without a person\textquotesingle{}s approval.\nl Each proposal is within the agent\textquotesingle{}s limit of \$5,000 per transaction, but the two together total\nl \$8,000, which is more than the \$5,000 that remains. The reservation ledger handles the two\nl proposals one at a time. The first is approved, and \$4,000 is set aside for it. The second is\nl declined because only \$1,000 remains. [1] ChainIT proposes the following improvement for\nl deployments. An organization\textquotesingle{}s limit should apply to the total of everything spent under it,\nl whichever agent, session, delegate, or payment method is used. Otherwise, the limit could be\nl avoided by splitting one payment into several smaller ones, or by switching from one agent or\nl identity to another.\par}
\vgap{11.92}
{\fontsize{11bp}{14.240bp}\selectfont The specification for each deployment must state how the limit is calculated. It must address five\nl things: how amounts in other currencies are converted; whether fees count toward the limit;\nl when each period begins and ends; how long an amount stays set aside if the payment is not\nl sent; and how a payment that has been sent but not yet confirmed counts toward the limit.\par}
\vgap{11.88}
{\fontsize{11bp}{14.280bp}\selectfont When a payment has been sent and its outcome is not yet known, the amount set aside for it\nl stays in place. It is not released simply because the EAC, which is valid only for a short time, has\nl expired. [4, 5, 7]\par}
\vgap{37.36}
\hbs{16.400}
\subsection*{3.5 \ A \$50,000 proposal is sent to people with authority to decide it}
\vgap{13.12}
{\fontsize{11bp}{14.240bp}\selectfont \lsp The agent prepares a proposal to pay \$50,000 to a new vendor. The agent has no authority to\nl make this payment itself; the amount exceeds its \$5,000 limit, and the vendor is not on its\nl approved list. The agent does have permission to send a proposal of this kind to a person for\nl decision. Because the amount is more than \$25,000, the ARP requires two approvers: Jane and a\nl second authorized person. Each of them must personally hold enough authority to approve the\nl payment. Evidence confirming the vendor\textquotesingle{}s identity and the account to be paid must be obtained\nl first. Both approvers must then approve exactly the same transaction details. [1, 2]\pgbreak\nl The decision records that the payment rests on the authority of Jane and the second approver,\nl and on the limit that applies to them. It does not rest on the agent\textquotesingle{}s authority. The \$50,000 does\nl not count against the agent\textquotesingle{}s \$25,000 monthly limit, and that limit is not increased to make room\nl for it. Acme\textquotesingle{}s organization-wide limits and all other controls still apply. Acme may set up the\nl system to place a temporary hold on the \$50,000 while the proposal is under review. A\nl temporary hold does not allow the payment to be sent, and it is not the confirmed set-aside that\nl an EAC requires.\par}
\vgap{11.90}
{\fontsize{11bp}{14.256bp}\selectfont After both approvals are given, the exact transaction is evaluated again and reaches a final\nl decision of Allow. The \$50,000 is then set aside against the approvers\textquotesingle{} limit, in a single step that\nl no other request can interrupt. An EAC may then be issued for the party and session approved\nl to carry out the payment, and for the specific system that will receive it. The agent\textquotesingle{}s own\nl delegation does not change. Its next proposal is still subject to the original limits of \$5,000 per\nl transaction and \$25,000 per month.\par}
\vgap{37.20}
\hbs{16.560}
\subsection*{3.6 \ An approval cannot be reused if the terms, the evidence, or the receiving account\texorpdfstring{\nl}{ }changes}
\vgap{13.14}
{\fontsize{11bp}{14.220bp}\selectfont \lsp Once a payment instruction has been approved, none of the following can be changed without a\nl new decision: the account, the payee, the amount, the asset, the blockchain network, a material\nl fee, or a commercial term. If any of them changes, the transaction must be put into the standard\nl form again and evaluated under current policy, and any approval that was required must be\nl obtained again.\par}
\vgap{11.88}
{\fontsize{11bp}{14.280bp}\selectfont What an approver sees on screen should be generated directly from the standard form of the\nl transaction. It should not be a summary prepared separately, because a separate summary may\nl not match what is actually being approved.\par}
\vgap{11.94}
{\fontsize{11bp}{14.220bp}\selectfont The standard form produces the same cryptographic fingerprint every time only if the format of\nl the data is precisely specified. The JSON Canonicalization Scheme (JCS) is one published method\nl for writing data in a single, consistent format. JCS governs format only. It does not determine\nl which business details, such as the amount and the payee, must be included; the specification\nl must define those separately. [4, 12]\par}
\vgap{12.17}
{\fontsize{11bp}{14.229bp}\selectfont When screening returns a possible match, the transaction goes to Hold or Review, as the\nl organization has configured. A status of Prohibit applies only when the evidence and the policy\nl establish that the transaction is subject to a mandatory restriction, such as a confirmed sanctions\nl match. A name appearing in a screening result is not enough. When evidence is out of date, or\nl required status information cannot be obtained, the transaction receives the status the\nl specification defines for that situation, and it cannot proceed. A new final Allow is possible only\nl after the evidence has been updated as policy requires, or after another process that policy\nl permits has been completed. [2]\par}
\pagetop
\vgap{-15.20}
\hbs{16.400}
\subsection*{3.7 Unknown submission is not permission to retry}
\vgap{13.12}
{\fontsize{11bp}{14.240bp}\selectfont \lsp Suppose the adapter sends a payment to the payment network and receives no response before\nl it stops waiting. The payment may or may not have gone through. The fact that an EAC can be\nl used only once does not guarantee that the payment network processes the payment only once.\nl The transaction is therefore given a status of unknown outcome.\par}
\vgap{11.90}
{\fontsize{11bp}{14.256bp}\selectfont Before anyone decides whether to send the payment again, the adapter finds out what\nl happened to the first attempt. It does this by looking up the identifiers already assigned to that\nl attempt: the unique key that lets a duplicate request be recognized, the payment provider\textquotesingle{}s\nl reference number, the one-time number included in the request, or the transaction\textquotesingle{}s identifier on\nl the blockchain. The payment is never resent without that check, and it is never switched\nl automatically to a different payment network. [1, 4, 5, 7]\par}
\vgap{11.88}
{\fontsize{11bp}{14.280bp}\selectfont Payment networks send notices reporting what happened to a payment. A notice can arrive\nl twice, and notices can arrive in the wrong order. Neither may cause a second payment, a second\nl currency conversion, a second payout, or a second accounting entry. Three steps each need their\nl own protection against duplicates: receiving the notice, moving the money, and posting the entry\nl to the general ledger.\par}
\vgap{11.88}
{\fontsize{11bp}{14.280bp}\selectfont A payment that has been sent but not confirmed continues to count against the applicable limit\nl until its actual outcome is known. A transfer that cannot be reversed is not erased by a later\nl refund. The refund is a new transaction, linked to the original and subject to its own controls.\par}
\vgap{37.12}
\hbs{16.400}
\subsection*{3.8 Buyer-agent and seller-agent commerce}
\vgap{6.18}
{\fontsize{11bp}{14.220bp}\selectfont {\bfseries Illustrative proposed application profile.} A buyer\textquotesingle{}s agent requests equipment from a seller\textquotesingle{}s\nl agent. The buyer grant permits a purchase within a price and product category. The seller grant\nl separately permits quoting, committing available inventory, and accepting approved terms. Both\nl grants and the relevant object, offer, commercial \href{https://www.pactvera.com/}{Pactvera}, payment, destination, and fulfillment\nl conditions are checked before the governed action proceeds. [8, 9]\par}
\vgap{12.24}
{\fontsize{11bp}{14.160bp}\selectfont \lsp If the price, a delivery condition, the warranty, or the account to be paid is revised, the result is a\nl new version of the agreement. An approval given for the earlier version does not apply to the\nl new one.\par}
\vgap{12.24}
{\fontsize{11bp}{14.160bp}\selectfont Holding inventory for an order and setting aside money for a payment are separate controls.\nl Doing one does not accomplish the other.\par}
\vgap{11.93}
{\fontsize{11bp}{14.230bp}\selectfont Evidence from the seller that goods were shipped does not show that the buyer accepted them.\par}
\vgap{12.24}
{\fontsize{11bp}{14.160bp}\selectfont Where the person receiving the goods must be verified, the verification takes place when the\nl goods are handed over. The fact that the purchasing agent was eligible to buy does not show\nl that the person who actually receives the goods is eligible to receive them.\par}
\pagetop
\vgap{-14.26}
{\fontsize{11bp}{14.256bp}\selectfont \lsp Some transactions are completed in stages. For example, the buyer pays a deposit, the seller\nl delivers, the buyer accepts the goods, and the buyer pays the balance. The \href{https://www.pactvera.com/}{Pactvera} can link\nl each of those stages. Each payment within the transaction receives its own authorization, for its\nl exact amount, and its own record of what happened. If the seller performs only in part, the buyer\nl rejects the goods, the parties dispute whether the goods were accepted, or a payout fails, the\nl record shows it.\par}
\vgap{11.92}
{\fontsize{11bp}{14.240bp}\selectfont This example illustrates how the architecture can be applied. ChainIT does not claim that\nl payment and delivery, which take place in separate systems, are guaranteed either to be\nl completed together or not to happen at all. ChainIT also does not claim that the agreement is\nl automatically enforceable as a matter of law.\par}
\pagetop
\vgap{-15.12}
\section*{4 - Provable, Not Asserted}
\vgap{13.12}
\hbs{16.400}
\subsection*{4.1 Transaction evidence and the limits of proof}
\vgap{5.91}
{\fontsize{11bp}{14.252bp}\selectfont \lsp The EAC itself is valid only for a short time, and it is not stored in the permanent record in a\nl form that could be used again. What the permanent record keeps is the history of each EAC, in\nl records called Execution Authorization Lifecycle \href{https://chainit.com/product/data-tokenization/}{VDTs}. Those records show when the EAC was\nl issued and how it ended: it was used, it expired, it was canceled, or it was rejected. Other\nl records, linked to these, show the proposal, the policy decision, the amount set aside, the\nl approvals, the sending of the payment to the payment network, the results, and the\nl reconciliation. No earlier entry in the record is ever changed. [1] When a transaction has ended,\nl whether it was completed, failed, or was canceled, a \href{https://chainit.com/}{Valitorum} seals the record of it so that the\nl record cannot be changed. A rule set in advance determines when the record is complete\nl enough to seal. If something happens after sealing, such as a return, a reversal, a recall of the\nl payment, a dispute, or a refund, a new record is created and linked to the original. Where\nl appropriate, a Supplemental Valitorum is issued that refers to the original. The original is not\nl changed. A sealed record of a transaction that failed or was canceled is never described as a\nl successfully completed transaction. [1-4]\par}
\vgap{6.38}
{\fontsize{11bp}{14.256bp}\selectfont Independent verification establishes the provenance, integrity, bindings, and recorded decision\nl state supported by the evidence. It does not make an incorrect source fact true, prove an\nl unobserved physical event, or give every verifier access to restricted source systems. \ Evidence\nl that is subject to access restrictions stays in the system where it is authorized to be kept. If\nl required evidence is missing, the record states that it is missing. The transaction is not shown as\nl complete. [2, 4]\par}
\vgap{26.32}
\hbs{16.400}
\subsection*{4.2 \ Testing program and groups of test scenarios}
\vgap{12.84}
{\fontsize{11bp}{14.280bp}\selectfont \lsp The testing program keeps four things separate: the controls that have been specified, the tests\nl that are planned, the tests that have been run, and the results that were observed. What follows\nl is a summary of the companion test plans. It is not a report that the tests have been passed.\par}
\vgap{11.92}
{\fontsize{11bp}{14.240bp}\selectfont Each test result must identify the version of the software tested, the systems included in the\nl test, the customer account used, the versions of the policy and the specification that applied, the\nl sources of the evidence, the adapters used, the date of the test, and the evidence supporting the\nl result. [5-7]\par}
\pagetop
\tabgap{-10.32}
\begin{acctab}{-1.20}{12.480}{3.42}{\carlito}{202934}
\trule{470.40}
\trow{22.32}{4F6228}{\tcf{120.24}{\carlito\bfseries\color[HTML]{FFFFFF} Program}\tc{350.16}{\carlito\bfseries\color[HTML]{FFFFFF} Cohorts and validation focus}}
\trule{470.40}
\trow{62.88}{FFFFFF}{\tcf{120.24}{\carlito Authority pilot, v7.0 [5]}\tc{350.16}{\carlito A-D: routine payee, threshold step-up, new payee, and destination change. E-J:\nl ambiguity, revocation, concurrency, rail uncertainty, mutation/replay, and\nl proposal routing. K-M: cross-subject parity, predicate/disposition separation, and\nl Review or Stale/Unknown.}}
\trule{470.40}
\trow{61.92}{FFFFFF}{\tcf{120.24}{\carlito Compliance pilot, v4.1 [6]}\tc{350.16}{\carlito Routine evidence; enhanced controls; potential match versus confirmed\nl restriction; source outage and staleness; policy changes; jurisdiction-specific\nl evidence; disclosure probing; append-only override; predicate separation;\nl authority-interface propagation; issuer/signature failure.}}
\trule{470.40}
\trow{48.72}{FFFFFF}{\tcf{120.24}{\carlito \href{https://chainit.com/white-papers/}{Transaction Truth} pilot,\nl v2.1 [7]}\tc{350.16}{\carlito Individual wallet (C-I), organizational wallet (C-O), merchant acceptance (C-M),\nl route/fallback (C-R), agent/workflow proposal (C-A), and resilience/recovery (C-X).\nl Live reliance is separately gated for the declared profile.}}
\trule{470.40}
\end{acctab}
\vgap{21.04}
\hbs{16.400}
\subsection*{4.3 Required adversarial outcomes}
\tabgap{30.48}
\begin{acctab}{-1.44}{12.480}{3.36}{\carlito}{202934}
\trule{470.88}
\trow{22.08}{4F6228}{\tcf{137.52}{\carlito\bfseries\color[HTML]{FFFFFF} Test family}\tc{333.36}{\carlito\bfseries\color[HTML]{FFFFFF} Required outcome and evidence}}
\trule{470.88}
\trow{35.28}{FFFFFF}{\tcf{137.52}{\carlito Credential and context\nl substitution}\tc{333.36}{\carlito Reject wrong subject, tenant, session, key, audience, expired or replayed\nl credentials; show no unauthorized side effect.}}
\trule{470.88}
\trow{35.28}{FFFFFF}{\tcf{137.52}{\carlito Transaction and terms\nl mutation}\tc{333.36}{\carlito Changed material fields produce a new digest and decision; the prior\nl authorization cannot commit the changed instruction.}}
\trule{470.88}
\trow{35.52}{FFFFFF}{\tcf{137.52}{\carlito Revocation, staleness, or clock\nl failure}\tc{333.36}{\carlito Enforce the declared freshness and status policy; no undocumented favorable\nl fallback. Record propagation delay.}}
\trule{470.88}
\trow{34.56}{FFFFFF}{\tcf{137.52}{\carlito Concurrent and split proposals}\tc{333.36}{\carlito Preserve per-transaction and shared aggregate bounds; no double reservation\nl or overspend.}}
\trule{470.88}
\trow{35.28}{FFFFFF}{\tcf{137.52}{\carlito Step-up and proposal routing}\tc{333.36}{\carlito No execution from provisional/non-Allow state; verify independent approver\nl authority, quorum, final re-evaluation, and unchanged standing grant.}}
\trule{470.88}
\trow{35.52}{FFFFFF}{\tcf{137.52}{\carlito Uncertain submission and\nl event disorder}\tc{333.36}{\carlito Reconcile before retry; no duplicate economic action or accounting posting,\nl and no premature release of unresolved exposure.}}
\trule{470.88}
\trow{34.56}{FFFFFF}{\tcf{137.52}{\carlito Policy, tool, and workload\nl changes}\tc{333.36}{\carlito Preserve version lineage and apply the required revalidation; no self-approved\nl scope expansion or alternate-path bypass.}}
\trule{470.88}
\trow{35.28}{FFFFFF}{\tcf{137.52}{\carlito Disclosure and lifecycle\nl integrity}\tc{333.36}{\carlito Reject unauthorized evidence access; preserve prior records and link later\nl exceptions without false completion.}}
\trule{470.88}
\trow{46.56}{FFFFFF}{\tcf{137.52}{\carlito Bilateral authority and\nl fulfillment}\tc{333.36}{\carlito In the proposed commerce profile, reject missing seller authority or recipient\nl eligibility; do not infer acceptance from dispatch or close an unresolved\nl milestone.}}
\trule{470.88}
\end{acctab}
\pagetop
\vgap{-14.28}
{\fontsize{11bp}{14.280bp}\selectfont The tests summarized here come from the companion test plans. They cover seven subjects:\nl credentials, transactions, current status, limits, additional approval, recovery from failures, and\nl disclosure of information.\par}
\vgap{11.92}
{\fontsize{11bp}{14.240bp}\selectfont Two further groups of tests are proposed and have not yet been made part of the approved\nl specification. The first covers changes to an agent\textquotesingle{}s software or tools. The second covers a wider\nl set of cases involving transactions between a buyer\textquotesingle{}s agent and a seller\textquotesingle{}s agent, and the delivery\nl of goods or services.\par}
\vgap{11.88}
{\fontsize{11bp}{14.280bp}\selectfont Some tests check that the system refuses a request it should refuse. Each of those tests must\nl confirm two things: that the request was refused, and that nothing unauthorized happened as a\nl result of the attempt. A refusal alone does not show that the system is safe. [5-7]\par}
\vgap{37.36}
\hbs{16.400}
\subsection*{4.4 Measure security and operating value separately}
\vgap{13.20}
{\fontsize{11bp}{14.160bp}\selectfont \lsp To be accepted, the system must complete the defined set of tests without any of the following\nl critical failures:\par}
\vgap{13.20}
{\fontsize{11bp}{13.200bp}\selectfont\leftskip=36bp \bul a decision of Allow for a transaction that should not have been approved;\par}
\vgap{0.24}
{\fontsize{11bp}{13.200bp}\selectfont\leftskip=36bp \bul a transaction carried out without authorization;\par}
\vgap{0.24}
{\fontsize{11bp}{13.200bp}\selectfont\leftskip=36bp \bul a captured request or credential used successfully a second time;\par}
\vgap{0.24}
{\fontsize{11bp}{13.200bp}\selectfont\leftskip=36bp \bul the same payment, or other movement of money, occurring twice;\par}
\vgap{-0.00}
{\fontsize{11bp}{13.200bp}\selectfont\leftskip=36bp \bul a shared limit being exceeded; or\par}
\vgap{0.24}
{\fontsize{11bp}{13.200bp}\selectfont\leftskip=36bp \bul restricted information disclosed without authorization.\par}
\vgap{10.96}
{\fontsize{11bp}{14.240bp}\selectfont If a single critical failure occurs, reliance on the system for live transactions must stop. The failure\nl must be contained and corrected, the tests must be run again, and the system must be approved\nl again before use resumes. Completing the tests without a critical failure is a condition of\nl acceptance. It does not prove that no failure will occur in the future. [5-7]\par}
\vgap{12.24}
{\fontsize{11bp}{14.160bp}\selectfont Reports on performance and business value should disclose the number of transactions\nl measured, the period over which they were observed, anything that was excluded, and the\nl earlier figures the results are compared against.\par}
\vgap{12.16}
{\fontsize{11bp}{14.240bp}\selectfont The time taken to reach a decision should be measured separately for three cases: when the\nl evidence was already on hand, when the evidence had to be obtained again, and when a person\nl had to review the transaction. The time taken for signing, settlement, payout, reconciliation, and\nl retrieval of evidence should each be measured separately as well.\par}
\vgap{11.88}
{\fontsize{11bp}{14.280bp}\selectfont The following should be reported for each group: how many transactions were completed\nl without a person\textquotesingle{}s involvement; how many required a person\textquotesingle{}s involvement; how many were\nl placed on Hold or sent for Review when they should not have been; how long a revocation took\nl to reach every system; how transactions with an unknown outcome were resolved; and whether\nl the evidence for each transaction was complete.\par}
\pagetop
\vgap{-14.16}
{\fontsize{11bp}{14.160bp}\selectfont A performance target becomes a commitment for a deployment only after it has been measured\nl and a person accountable for it has approved it.\par}
\pagetop
\vgap{-15.12}
\section*{5 - Business Value for Agentic Complete Commerce}
\vgap{13.12}
\hbs{16.400}
\subsection*{5.1 Controlled autonomy across the value chain}
\vgap{5.94}
{\fontsize{11bp}{14.220bp}\selectfont The commercial value is the ability to automate authorized activity without transferring\nl organizational control to the agent. Bounded autonomy supports routine purchasing and\nl payment; portable delegation gives counterparties and auditors attributable evidence; exact-\nlh action controls expose changed terms; and common lifecycle records connect finance,\nl procurement, operations, and dispute resolution. [1-4]\par}
\vgap{27.29}
{\fontsize{11bp}{14.230bp}\selectfont\bfseries\leftskip=36bp What changes for each executive:\par}
\vgap{14.32}
{\fontsize{11bp}{14.240bp}\selectfont\leftskip=36bp {\bfseries Chief Financial Officer.} Routine vendor payments run inside limits the finance team sets,\nl without a person approving each one, while new payees, changed bank details and high-\nlh value payments still reach the right approvers. Budget limits hold across every agent, so\nl splitting a payment or adding agents cannot get around them.\par}
\vgap{14.32}
{\fontsize{11bp}{14.240bp}\selectfont\leftskip=36bp {\bfseries Chief Risk Officer and Chief Compliance Officer}. Every agent action traces to a verified\nl person or organization, the authority they granted, the compliance evidence current at\nl that moment and the exact transaction approved. A potential sanctions match holds the\nl payment for review before money moves, rather than surfacing afterward.\par}
\vgap{14.32}
{\fontsize{11bp}{14.240bp}\selectfont\leftskip=36bp {\bfseries Chief Information Officer and Chief Information Security Officer.} Agents never hold\nl payment credentials or custody keys. A compromised or manipulated agent can propose,\nl but it cannot approve itself or execute outside its grant. A kill switch can stop one agent,\nl one delegation or one payment rail without stopping the rest.\par}
\vgap{13.92}
{\fontsize{11bp}{14.400bp}\selectfont\leftskip=36bp {\bfseries Procurement and operations.} The agreement, payment, delivery and acceptance sit in\nl one record, so a dispute starts from evidence rather than reconstruction.\par}
\tabgap{30.96}
\begin{acctab}{-4.08}{12.480}{3.36}{\carlito}{202934}
\trule{476.16}
\trow{22.56}{4F6228}{\tcf{121.92}{\carlito\bfseries\color[HTML]{FFFFFF} Application}\tc{354.24}{\carlito\bfseries\color[HTML]{FFFFFF} Proposed customer value and retained control}}
\trule{476.16}
\trow{36.48}{FFFFFF}{\tcf{121.92}{\carlito Procurement and accounts\nl payable}\tc{354.24}{\carlito Automate known-vendor activity while retaining budget, new-payee, destination-\nlh change, and quorum controls.}}
\trule{476.16}
\trow{36.48}{FFFFFF}{\tcf{121.92}{\carlito Merchant and marketplace\nl commerce}\tc{354.24}{\carlito Connect verified buyer/seller authority, commercial terms, supported payments,\nl fulfillment, and exceptions.}}
\trule{476.16}
\trow{36.48}{FFFFFF}{\tcf{121.92}{\carlito Treasury and multi-rail\nl settlement}\tc{354.24}{\carlito Evaluate only qualified routes and custody profiles; preserve exact economic terms\nl and payout evidence.}}
\trule{476.16}
\trow{36.00}{FFFFFF}{\tcf{121.92}{\carlito Services and staged\nl performance}\tc{354.24}{\carlito Link milestone evidence and authorized acceptance to conditional consideration\nl without treating a claim of performance as proof.}}
\trule{476.16}
\end{acctab}
\pagetop
\vgap{-14.16}
{\fontsize{11bp}{14.160bp}\selectfont The uses described in this section are possible applications. ChainIT does not claim that each one\nl is available to every customer, and it has not measured any savings from them.\par}
\vgap{12.18}
{\fontsize{11bp}{14.220bp}\selectfont ChainIT may charge separately for different services: verifying identity, answering questions\nl about a party\textquotesingle{}s authority, making compliance decisions, carrying out and coordinating\nl transactions, and keeping evidence. Which services are offered in a given arrangement, and who\nl is responsible for each, depends on what each participating company is actually able to do and is\nl responsible for doing.\par}
\vgap{37.36}
\hbs{16.400}
\subsection*{5.2 ChainIT Pay: \ The same controls apply to every payment method}
\vgap{5.90}
{\fontsize{11bp}{14.256bp}\selectfont {\bfseries Pay as you want. Get paid as you want.} In this architecture, the commercial \href{https://www.pactvera.com/}{Pactvera} settles\nl through \href{https://chainit.com/product/digital-pay/}{ChainIT Pay}, and that proposition means selecting among supported, qualified payment\nl and settlement options rather than giving an agent unrestricted route choices. ChainIT Pay\nl connects the governed transaction to available card, ACH, wire, instant-payment, stablecoin,\nl wallet, or other qualified partner profiles. The payer\textquotesingle{}s funding preference and the merchant\textquotesingle{}s\nl receipt preference are distinct inputs. [3, 4]\par}
\vgap{6.36}
{\fontsize{11bp}{14.280bp}\selectfont An organization can keep its current payment platform. The authority, compliance, and evidence\nl controls described here are designed to govern a transaction alongside existing processors,\nl banks, and treasury systems, so adopting them does not require replacing those systems.\par}
\vgap{12.16}
{\fontsize{11bp}{14.240bp}\selectfont \lsp The terms the parties accept must state the following: any conversion between currencies, or\nl between a digital asset and traditional currency; the fees; the account or address to be paid; the\nl timing of the payment; who holds the funds or assets while the transaction is in progress; and\nl the rights each party has in relation to the payment.\par}
\vgap{11.88}
{\fontsize{11bp}{14.280bp}\selectfont If the chosen payment method cannot be used, and a substitute method would change a material\nl detail, the transaction must be put into the standard form again and must go through the\nl authorization process again.\par}
\vgap{11.88}
{\fontsize{11bp}{14.280bp}\selectfont Three distinctions must be kept clear. Receiving a stablecoin is not the same as receiving a\nl payout in traditional currency. A signed payment instruction is not a settled payment. A \href{https://www.pactvera.com/}{Pactvera},\nl by itself, is not a licensed custody service or a licensed escrow service.\par}
\vgap{36.40}
\hbs{16.400}
\subsection*{5.3 CAAP and CAPP: the agentic protocols}
\vgap{5.92}
{\fontsize{11bp}{14.240bp}\selectfont ChainIT presents the agent controls in this paper through two protocols. {\bfseries CAAP} answers whether\nl the authority holds and whether the parties behind the agent are in compliance. {\bfseries CAPP} answers\nl how an authorized agent pays. Neither protocol is a new source of authority; each presents the\nl architecture of Sections 2 and 3 to a relying party. [1-4]\par}
\vgap{6.38}
{\fontsize{11bp}{14.256bp}\selectfont CAAP carries the Agent Subject Profile, the Agent Authority \href{https://chainit.com/product/data-tokenization/}{VDT}, and the session and per-\nlh request proofs of Sections 2.2 through 2.4, together with the current compliance status of the\pgbreak\nl delegating individual and, where applicable, the organization. A seller can verify the ChainIT\nl issuer signature, credential freshness and status, the per-request signature, and whether a single\nl request falls within the delegated scope locally, without a call to ChainIT for each request.\nl Delegated authority cannot exceed what the individual and organization hold, revocation takes\nl effect at the next status refresh under the declared freshness bound, and policy may require\nl biometric step-up for high-risk actions. [1, 2]\par}
\vgap{6.38}
{\fontsize{11bp}{14.263bp}\selectfont CAPP is the payment counterpart. It is designed to be built into \href{https://chainit.com/product/digital-pay/}{ChainIT Pay} and can also be\nl implemented separately for a seller that wants the protocol without the full payment platform. A\nl payment is evaluated against the delegated spend limits before it is released, and its record links\nl the payment to the agent, the authorizing person, and the purchase in the same immutable,\nl append-only record as the authority. Where a purchase is made under an agreement, payment\nl under the commercial \href{https://www.pactvera.com/}{Pactvera} is processed through ChainIT Pay. The agreement, the agent\textquotesingle{}s\nl authority, and the payment are then linked in one record and can be checked against one\nl another. Sellers can keep the payment platform they already use.\par}
\vgap{27.29}
{\fontsize{11bp}{14.230bp}\selectfont\bfseries\leftskip=36bp CAAP also works alongside x402.\par}
\vgap{11.92}
{\fontsize{11bp}{14.240bp}\selectfont\leftskip=36bp A seller that already accepts x402 payments does not have to adopt CAPP. The seller can\nl use CAAP to verify the agent\textquotesingle{}s authority and then take payment through its existing x402\nl process. The three ways of connecting to ChainIT that are described in Section 6.2 still\nl apply.\par}
\vgap{11.92}
{\fontsize{11bp}{14.240bp}\selectfont\leftskip=36bp A seller can check for itself, without contacting ChainIT, whether a single request is\nl within the agent\textquotesingle{}s authority. A limit on the total of many requests, such as a daily budget,\nl is different. Enforcing that kind of limit requires a reservation ledger that every payment\nl must pass through before it is sent (see Section 3.4).\par}
\vgap{12.14}
{\fontsize{11bp}{14.256bp}\selectfont\leftskip=36bp When payment is made through CAPP, \href{https://chainit.com/product/digital-pay/}{ChainIT Pay} is designed to provide that\nl enforcement. When payment is made through x402 outside ChainIT, ChainIT only\nl records decisions or advises the seller\textquotesingle{}s system, and it does not block the payment. The\nl exception is a deployment set up so that every payment must be approved by ChainIT\nl before it is sent. The specification for each deployment must state which of these\nl arrangements applies.\par}
\vgap{36.16}
\hbs{16.400}
\subsection*{5.4 Complement existing commerce and agent protocols}
\vgap{5.88}
{\fontsize{11bp}{14.280bp}\selectfont Existing standards already contribute useful controls. UCP\textquotesingle{}s AP2 documentation describes\nl signed checkout commitments and payment mandates tied to checkout state. OAuth supports\nl granular authorization and sender-constrained tokens. {\bfseries The card networks are building their own}\nl {\bfseries agent controls, including Visa\textquotesingle{}s Trusted Agent Protocol and Mastercard Agent Pay, both}\nl {\bfseries introduced in 2025. ChainIT is designed to supply the principal authority and exact-transaction}\nl {\bfseries evidence those protocols rely on, not to replace them.} \ ChainIT builds on those mechanisms\nl rather than claim substitution. [10, 11, 14]\par}
\pagetop
\vgap{-14.24}
{\fontsize{11bp}{14.240bp}\selectfont {\bfseries Proposed interoperability direction:} preserve a verifiable mapping from the external\nl intent/order and authorization to the ChainIT principal, delegation, policy/evidence versions,\nl exact digest, execution audience, reservation, outcome, and evidence references. Candidate\nl integration surfaces include UCP/AP2, Agentic Commerce Protocol (ACP), Agent2Agent (A2A),\nl Model Context Protocol (MCP), and x402, Visa Trusted Agent Protocol and Mastercard Agent\nl Pay. \ Each of these standards does a different job. They should not be treated as though they\nl were a single standard for authorizing transactions. [14-18]\par}
\vgap{12.24}
{\fontsize{11bp}{14.160bp}\selectfont \lsp For each outside standard, ChainIT can prepare a document showing how that standard\textquotesingle{}s terms\nl correspond to ChainIT\textquotesingle{}s. Each of those documents should do five things:\par}
\vgap{13.20}
{\fontsize{11bp}{13.200bp}\selectfont\leftskip=36bp \bul identify the exact version of the outside standard it is based on;\par}
\vgap{0.24}
{\fontsize{11bp}{13.200bp}\selectfont\leftskip=36bp \bul state what additional data fields ChainIT requires, and confirm that no material detail of a\nl transaction is lost or altered when it is translated from one format to the other;\par}
\vgap{0.24}
{\fontsize{11bp}{13.200bp}\selectfont\leftskip=36bp \bul identify where the controls are actually enforced and which system enforces them;\par}
\vgap{0.24}
{\fontsize{11bp}{13.200bp}\selectfont\leftskip=36bp \bul include test cases that should succeed and test cases that should be refused; and\par}
\vgap{-0.00}
{\fontsize{11bp}{13.200bp}\selectfont\leftskip=36bp \bul state what happens when something fails.\par}
\vgap{10.92}
{\fontsize{11bp}{14.280bp}\selectfont Compatibility with these standards is a goal of ChainIT\textquotesingle{}s engineering work. Building an\nl integration, testing that it works with other parties\textquotesingle{} systems, and confirming that it conforms to\nl the standard are three separate steps, and each requires its own evidence. This paper does not\nl claim that any ChainIT integration with these standards is in use, or that the groups responsible\nl for the standards have endorsed ChainIT.\par}
\vgap{37.36}
\hbs{16.400}
\subsection*{\texorpdfstring{\color[HTML]{24313A}}{}5.5 How to start}
\vgap{0.86}
{\fontsize{11bp}{14.256bp}\selectfont A first deployment is deliberately narrow. Choose one agent class, one payment rail and a set of\nl known vendors, such as cloud-services or software subscriptions under a defined monthly\nl budget. Run the controls in shadow mode first: ChainIT evaluates each real proposal alongside\nl the existing approval process, which stays in charge, so the organization can compare decisions\nl before any agent moves money. When the results meet the organization\textquotesingle{}s acceptance criteria,\nl transactions inside the approved limits move to live execution.\par}
\vgap{14.34}
{\fontsize{11bp}{14.220bp}\selectfont Agree on the measures before the pilot starts: the share of proposals completed without manual\nl intervention, false holds and reviews, the time to revoke a delegation everywhere it applies,\nl recovery from uncertain payment outcomes, and evidence completeness for every transaction.\nl Expand to new agent classes, rails or actions beyond payment only after each has its own\nl defined profile and validation, as Section 6.2 describes.\par}
\pagetop
\vgap{-15.12}
\section*{6 – Deployment Posture and Governance}
\vgap{13.12}
\hbs{16.400}
\subsection*{6.1 Capability-level implementation status}
\vgap{5.90}
{\fontsize{11bp}{14.256bp}\selectfont \lsp The table below shows how ChainIT\textquotesingle{}s source documents classify each component. It does not\nl treat a design that has been described as a feature that is in use. A protocol can be published\nl while some of its components are still in development or are only proposed. Where the status of\nl a protocol and the status of one of its components differ, the status of the component controls.\nl The fact that a protocol has been published does not mean it has been certified as secure, and it\nl is not a commitment to any level of service. [1-4]\par}
\tabgap{31.20}
\begin{acctab}{-5.52}{12.480}{3.36}{\carlito}{202934}
\trule{479.04}
\trow{21.84}{4F6228}{\tcf{159.12}{\carlito\bfseries\color[HTML]{FFFFFF} Capability}\tc{152.40}{\carlito\bfseries\color[HTML]{FFFFFF} Source characterization}\tc{167.52}{\carlito\bfseries\color[HTML]{FFFFFF} Deployment boundary}}
\trule{479.04}
\trow{47.76}{FFFFFF}{\tcf{159.12}{\carlito \href{https://chainit.com/product/identity-verification/}{ChainIT ID}, \href{https://chainit.com/product/business-verification/}{Org ID}, ARP; \href{https://www.pactvera.com/}{Pactvera},\nl \href{https://chainit.com/}{Valitorum}; general BRE}\tc{152.40}{\carlito Platform foundation [2]}\tc{167.52}{\carlito Confirm selected assurance,\nl configuration, coverage, and exact\nl lifecycle outputs.}}
\trule{479.04}
\trow{35.04}{FFFFFF}{\tcf{159.12}{\carlito \href{https://chainit.com/product/digital-pay/}{ChainIT Pay} multi-rail execution}\tc{152.40}{\carlito Platform foundation / integration-\nlh dependent [4]}\tc{167.52}{\carlito Limited to supported partner rails and\nl the actual enforcement path.}}
\trule{479.04}
\trow{59.28}{FFFFFF}{\tcf{159.12}{\carlito \href{https://chainit.com/insights/chainit-launches-provable-authority-as-u-s-generative-ai-enabled-fraud-losses-are-projected-to-reach-40-billion-by-2027/}{Authority Protocol} and Agent\nl Subject Profile controls}\tc{152.40}{\carlito Published protocol architecture;\nl implementation and conformance\nl required [1, 5]}\tc{167.52}{\carlito Registration, delegation, SAC/EAC,\nl reservation, and boundary behavior\nl require named-deployment\nl validation.}}
\trule{479.04}
\trow{72.00}{FFFFFF}{\tcf{159.12}{\carlito CAAP (ChainIT Agentic Authority\nl Protocol)}\tc{152.40}{\carlito Agent-facing presentation of the\nl \href{https://chainit.com/insights/chainit-launches-provable-authority-as-u-s-generative-ai-enabled-fraud-losses-are-projected-to-reach-40-billion-by-2027/}{Authority Protocol} and\nl Compliance Protocol controls;\nl implementation and conformance\nl required [1, 2, 5]}\tc{167.52}{\carlito Local seller verification, status refresh,\nl and compliance-status presentation\nl require named-deployment\nl validation.}}
\trule{479.04}
\trow{60.00}{FFFFFF}{\tcf{159.12}{\carlito CAPP (ChainIT Agentic Payment\nl Protocol)}\tc{152.40}{\carlito Proposed protocol in this edition;\nl technical specification pending}\tc{167.52}{\carlito No wire format or conformance\nl baseline is defined yet. Payment\nl execution remains limited by the\nl \href{https://chainit.com/product/digital-pay/}{ChainIT Pay} row and qualified rails.}}
\trule{479.04}
\trow{60.00}{FFFFFF}{\tcf{159.12}{\carlito Evidence Assertion \href{https://chainit.com/product/data-tokenization/}{VDTs}, CPP,\nl freshness, compliance\nl Workflow/Decision VDTs, disclosure\nl tiers}\tc{152.40}{\carlito Development / pilot [2]}\tc{167.52}{\carlito Source, issuer, audience, status, and\nl policy semantics must be configured\nl and tested.}}
\trule{479.04}
\trow{47.76}{FFFFFF}{\tcf{159.12}{\carlito Compliance Decision Permit\nl interface; manual review/override\nl architecture}\tc{152.40}{\carlito Proposed protocol control [2]}\tc{167.52}{\carlito No operational-reliance claim from\nl the interface definition alone.}}
\trule{479.04}
\trow{47.04}{FFFFFF}{\tcf{159.12}{\carlito Supplemental Valitorum}\tc{152.40}{\carlito Development / pilot [2]}\tc{167.52}{\carlito Validate later-exception linkage and\nl verification without modifying the\nl original.}}
\trule{479.04}
\end{acctab}
\pagetop
\tabgap{-10.32}
\begin{acctab}{-5.52}{12.480}{3.36}{\carlito}{202934}
\trule{479.04}
\trow{21.84}{4F6228}{\tcf{159.12}{\carlito\bfseries\color[HTML]{FFFFFF} Capability}\tc{152.40}{\carlito\bfseries\color[HTML]{FFFFFF} Source characterization}\tc{167.52}{\carlito\bfseries\color[HTML]{FFFFFF} Deployment boundary}}
\trule{479.04}
\trow{48.48}{FFFFFF}{\tcf{159.12}{\carlito MPC wallet using Nitro Enclaves}\tc{152.40}{\carlito Development / MVP [4]}\tc{167.52}{\carlito Engineering baseline controls actual\nl topology, signer independence, and\nl service status.}}
\trule{479.04}
\trow{47.76}{FFFFFF}{\tcf{159.12}{\carlito Wallet Execution Profile; exact EAC\nl enforcement inside signer domain}\tc{152.40}{\carlito Proposed execution profile [4]}\tc{167.52}{\carlito Requires qualified signer/adapter\nl implementation and profile-specific\nl testing.}}
\trule{479.04}
\trow{47.52}{FFFFFF}{\tcf{159.12}{\carlito Evidence, bank, custodian, issuer,\nl chain, liquidity, and partner\nl adapters}\tc{152.40}{\carlito External dependency [2, 4]}\tc{167.52}{\carlito Coverage, permissions, outcomes, and\nl contractual responsibilities remain\nl provider-dependent.}}
\trule{479.04}
\trow{60.48}{FFFFFF}{\tcf{159.12}{\carlito Expanded nonpayment actions and\nl external protocol mappings in this\nl edition}\tc{152.40}{\carlito Proposed application/deployment\nl enhancements}\tc{167.52}{\carlito Require profile definition,\nl implementation, validation, and\nl disclosure clearance; not existing\nl product claims.}}
\trule{479.04}
\end{acctab}
\vgap{36.16}
\hbs{16.400}
\subsection*{6.2 Profile-specific rollout, not a universal stablecoin prerequisite}
\vgap{13.15}
{\fontsize{11bp}{14.208bp}\selectfont \lsp The pilot of the \href{https://chainit.com/insights/chainit-launches-provable-authority-as-u-s-generative-ai-enabled-fraud-losses-are-projected-to-reach-40-billion-by-2027/}{Authority Protocol} proceeds in four stages. First, each component is tested\nl against its specification. Second, the components are tested together in a laboratory. Third, the\nl system runs alongside live transactions and records the decisions it would have made, without\nl controlling any of them (this is called shadow mode). Fourth, a small group of agents is allowed to\nl make real payments, within set limits, over one payment network for traditional currency, and\nl only to payees that are already known.\par}
\vgap{11.92}
{\fontsize{11bp}{14.240bp}\selectfont Payment in stablecoin is tested separately in the laboratory before it is used for real payments.\nl The pilot also tests transactions started by individuals and by organizations, to confirm that they\nl are subject to the same controls as transactions started by agents. ChainIT does not assume that\nl transactions started by people need weaker controls. [5]\par}
\vgap{12.16}
{\fontsize{11bp}{14.240bp}\selectfont ChainIT\textquotesingle{}s plan for the \href{https://chainit.com/white-papers/}{Transaction Truth} wallet is separate. It proceeds through these stages:\nl confirming which party is responsible for what, and approving the design; testing the multi-party\nl computation (MPC) components; wallets for individuals; wallets for organizations; accepting\nl stablecoin and converting it; operating across several payment networks and with financial\nl institutions; and, last, transactions carried out by agents under controls. Under that plan, agents\nl and automated workflows remain in the laboratory or in shadow mode. They may move real\nl money without a person\textquotesingle{}s approval only if that is separately approved. [3, 7]\par}
\vgap{11.88}
{\fontsize{11bp}{14.280bp}\selectfont The two plans cover different parts of the system. They complement each other; they do not\nl define authority in different ways. The pilot of agent authority over traditional currency does not\nl depend on stablecoin acceptance being in place first. Likewise, completing that pilot does not\nl show that any of the following has been tested: MPC, stablecoin, actions other than payment, or\nl transactions involving more than one agent.\par}
\pagetop
\vgap{-14.28}
{\fontsize{11bp}{14.280bp}\selectfont Each deployment must state which of three arrangements it uses: ChainIT only records decisions,\nl ChainIT advises another system that keeps control, or ChainIT blocks any transaction it has not\nl approved. A deployment may claim only the arrangement it has actually put in place.\par}
\vgap{38.56}
\hbs{16.400}
\subsection*{6.3 Accountable governance and independent control}
\vgap{13.14}
{\fontsize{11bp}{14.220bp}\selectfont \lsp Oversight of a deployment involves ten functions: Product, Engineering, Payments, Information\nl Security, Compliance, Legal, Finance, Treasury, Risk, and Operations. Each deployment has a\nl charter. The charter names the person accountable for each function. It states who has authority,\nl independent of the project team, to approve the deployment and to stop it. It also states what\nl each partner is responsible for.\par}
\vgap{11.92}
{\fontsize{11bp}{14.240bp}\selectfont Four roles must be kept separate: the people who write policy, the people who approve it, the\nl people who operate the systems that carry out transactions, and the people who administer the\nl evidence. No shared administrator account, or similar access, should allow one person to\nl perform more than one of those roles. [5-7]\par}
\vgap{11.93}
{\fontsize{11bp}{14.230bp}\selectfont The charter also fixes the following for the deployment:\par}
\vgap{13.20}
{\fontsize{11bp}{13.200bp}\selectfont\leftskip=36bp \bul the organization and the principal;\par}
\vgap{0.24}
{\fontsize{11bp}{13.200bp}\selectfont\leftskip=36bp \bul the approved description of each agent;\par}
\vgap{0.24}
{\fontsize{11bp}{13.200bp}\selectfont\leftskip=36bp \bul the Authority Policy Profile (APP) and the Compliance Policy Profile (CPP) that apply;\par}
\vgap{0.24}
{\fontsize{11bp}{13.200bp}\selectfont\leftskip=36bp \bul the data formats and the approved cryptographic methods;\par}
\vgap{0.24}
{\fontsize{11bp}{13.200bp}\selectfont\leftskip=36bp \bul the sources of evidence, and how recent the evidence from each source must be;\par}
\vgap{0.24}
{\fontsize{11bp}{13.200bp}\selectfont\leftskip=36bp \bul the tools the agents may use, and their limits;\par}
\vgap{0.24}
{\fontsize{11bp}{13.200bp}\selectfont\leftskip=36bp \bul the systems to which transactions may be sent;\par}
\vgap{0.00}
{\fontsize{11bp}{13.200bp}\selectfont\leftskip=36bp \bul the specification for each wallet and each payment network;\par}
\vgap{0.24}
{\fontsize{11bp}{13.200bp}\selectfont\leftskip=36bp \bul the period during which the deployment operates;\par}
\vgap{0.24}
{\fontsize{11bp}{13.200bp}\selectfont\leftskip=36bp \bul the monitoring and the record retention requirements; and\par}
\vgap{0.24}
{\fontsize{11bp}{13.200bp}\selectfont\leftskip=36bp \bul who is responsible for responding to incidents.\par}
\vgap{10.96}
{\fontsize{11bp}{14.240bp}\selectfont Certain changes must be reviewed before they are put into use. The review must be recorded,\nl and it must identify which tests have to be run again. Those changes are: a new type of agent; a\nl material change to an AI model or a tool; a changed threshold; a new counterparty or asset; and\nl a change to a specification.\par}
\vgap{11.92}
{\fontsize{11bp}{14.240bp}\selectfont Procedures that allow a person to recover from a failure, or to act in an emergency, do not waive\nl any requirement. The transaction details must still match what was approved. The person acting\nl must still have authority. The required number of approvers must still approve. The required\nl evidence must still be present.\par}
\vgap{12.24}
{\fontsize{11bp}{14.160bp}\selectfont For funds and data, a written record identifies which party does each of the following: controls\nl credentials and keys; receives or holds funds; performs screening and monitoring; submits\nl payment instructions; converts assets; pays the merchant; reconciles; handles exceptions; and\pgbreak\nl keeps restricted evidence. Each function must be assigned to a company that is legally\nl authorized to perform it.\par}
\vgap{12.24}
{\fontsize{11bp}{14.160bp}\selectfont Before ChainIT publicly releases any proposed addition, the addition must be reviewed for\nl patent and public-disclosure purposes. That review is a condition of release. It is not evidence\nl that an issued patent claim already covers the addition. [4-7]\par}
\vgap{36.40}
\hbs{16.400}
\subsection*{6.4 Incident containment and controlled restart}
\vgap{13.12}
{\fontsize{11bp}{14.240bp}\selectfont \lsp A kill switch is a control that stops new activity immediately. It should stop no more than is\nl needed to make the situation safe. Depending on the problem, it can stop a single agent, a single\nl delegation, a session or a key, a customer account, a particular receiving account, a provider, a\nl wallet, a payment network, or a wider part of the system that carries out transactions.\par}
\vgap{11.94}
{\fontsize{11bp}{14.220bp}\selectfont A kill switch cannot recall a payment instruction that has already been sent to an outside\nl payment network. After a kill switch is used, four steps must be completed before any payment\nl is attempted again: preserve the most recent status of each transaction that the evidence\nl supports; determine the outcome of every payment that was sent but not confirmed; revoke or\nl replace the affected credentials; and investigate the cause. [5, 7]\par}
\vgap{12.16}
{\fontsize{11bp}{14.240bp}\selectfont Before activity restarts, five conditions must be met. The problem must have been corrected.\nl The relevant tests must have been run again. Authority and evidence must be current. Funds and\nl outstanding obligations must have been reconciled. Security, compliance and legal, and\nl operations must each have approved the restart independently.\par}
\vgap{11.76}
{\fontsize{11bp}{14.400bp}\selectfont Recovery may not be used to weaken a control. It cannot reduce the number of signatures\nl required, create a new delegation, skip a control, or change the historical record.\par}

\pagetop
\vgap{-15.12}
\section*{7 - Related Work}
\vgap{9.53}
Least privilege and separation of privilege are long-standing design principles for protection mechanisms [25]. The confused-deputy problem describes a program that holds legitimate authority but is induced to exercise it on another party\textquotesingle{}s behalf [26]. Indirect prompt injection gives the same failure a new route in applications built on large language models [27], and OWASP lists excessive agency among the main risks of such applications [13]. OAuth Rich Authorization Requests and DPoP narrow and sender-constrain technical access [10, 11]. \href{https://chainit.com/white-paper-chainit-agentic-complete-commerce/}{ChainIT Agentic Complete Commerce} keeps these controls and connects them to a verified principal\textquotesingle{}s current delegation, a compliance decision and a credential for one exact transaction (Sections 1.3 and 2).

\vgap{6.47}
Recent work proposes infrastructure for AI agents. Chan et al. argue for visibility into deployed agents through agent identifiers, real-time monitoring and activity logging [28], and South et al. propose authenticated, authorized and auditable delegation of authority to AI agents that extends OAuth 2.0 and OpenID Connect [29]. Agent-payment protocols such as AP2, ACP and x402 standardize mandates, checkout and machine-initiated payment [14, 15, 18], and Lan et al. study replay and context-binding failures in AP2 [30]. This paper treats these protocols as candidate integration surfaces (Section 5.4); its subject is the authority, capacity reservation and evidence that a relying party needs before an agent\textquotesingle{}s proposal is executed.

\vgap{6.47}
The append-only lifecycle records and the sealed \href{https://chainit.com/}{Valitorum} relate to tamper-evident logging [31]. As Section 4.1 notes, independent verification establishes the integrity and recorded decision state of the evidence; it does not make an incorrect source fact true. The companion papers specify the \href{https://chainit.com/insights/chainit-launches-provable-authority-as-u-s-generative-ai-enabled-fraud-losses-are-projected-to-reach-40-billion-by-2027/}{Authority Protocol} [1], the Compliance Protocol [2] and the \href{https://chainit.com/white-papers/}{Transaction Truth} Architecture [3], and a further companion applies source-attributable evidence to merchant underwriting [32].

\pagetop
\vgap{-15.12}
\section*{8 – Conclusion}
\vgap{15.02}
{\fontsize{11bp}{14.256bp}\selectfont \lsp \href{https://chainit.com/white-paper-chainit-agentic-complete-commerce/}{ChainIT Agentic Complete Commerce} applies a single set of controls, covering authority,\nl compliance, the carrying out of transactions, and evidence, to work that registered agents\nl perform for verified principals. It keeps three distinctions. What an AI model produces is not\nl authority. An agent\textquotesingle{}s permission to operate in a session is not permission to pay. Confirmation\nl that a payment was made is not confirmation that the parties did everything the agreement\nl required.\par}
\vgap{11.93}
{\fontsize{11bp}{14.229bp}\selectfont Each component has its own function. The Agent Subject Profile establishes what the agent is.\nl The ARP and the Agent Authority \href{https://chainit.com/product/data-tokenization/}{VDT} establish what the organization has authorized the agent\nl to do. The Compliance Protocol determines whether current evidence and policy allow the\nl transaction to continue. The complete \href{https://chainit.com/insights/chainit-launches-provable-authority-as-u-s-generative-ai-enabled-fraud-losses-are-projected-to-reach-40-billion-by-2027/}{Authority Protocol} decides whether the exact action may\nl proceed. The qualified adapters enforce that decision. The \href{https://www.pactvera.com/}{Pactvera} and the lifecycle VDTs keep\nl the record of the transaction, and \href{https://chainit.com/}{Valitorum} seals the record of its outcome. CAAP\nl communicates the agent\textquotesingle{}s authority and compliance status to the parties that rely on them, and\nl CAPP carries the authorized payment. [1-4]\par}
\vgap{12.16}
{\fontsize{11bp}{14.240bp}\selectfont Beyond payment, ChainIT connects the other stages of a transaction: the search and the decision\nl to buy, the agreement, what each party gives the other, settlement, delivery, and anything that\nl goes wrong afterward. It does this without allowing a credential issued for a payment to be used\nl for any other action. Each extension to a new kind of action must be separately defined and\nl tested before it is used. In this way, agents can do useful work on their own and remain under\nl control as transactions move among people, organizations, agents, wallets, and payment\nl networks.\par}
\vgap{10.56}
{\fontsize{11.5bp}{16.080bp}\selectfont\color[HTML]{17354A} \lsp Agents propose; verified principals give them limited authority; fixed rules decide what is\nl carried out; and a permanent record shows what happened.\par}
\pagetop
\vgap{-15.36}
\section*{Key Terms and Document Precedence}
\vgap{12.12}
{\fontsize{11bp}{14.280bp}\selectfont CIT-PA-WP-7.0 controls shared \href{https://chainit.com/insights/chainit-launches-provable-authority-as-u-s-generative-ai-enabled-fraud-losses-are-projected-to-reach-40-billion-by-2027/}{Authority Protocol} terms, subjects, decisions, credentials,\nl reservation, and pre-execution flows. CIT-PC-WP-4.1 controls compliance evidence, CPP,\nl predicate/disposition semantics, freshness, and disclosure. CIT-TT-EWP-2.1 states the umbrella\nl architecture and strategy; CIT-TT-TCC-2.1 controls detailed wallet, custody, exact-transaction,\nl settlement, schema, threat-model, conformance, and implementation-status material. [1-4]\par}
\vgap{6.38}
{\fontsize{11bp}{14.263bp}\selectfont This edition uses the Compliance v4.1 naming correction rather than older v4.0 or v3.0 cross-\nlh references reproduced in some companion materials. It does not amend the controlling\nl protocols. Proposed nonpayment, operational-strengthening, and interoperability additions\nl remain application/deployment recommendations until incorporated into an approved profile.\nl Complete Commerce is the commercial scope; the formal architectural name remains {\bfseries ChainIT}\nl {\bfseries \href{https://chainit.com/white-papers/}{Transaction Truth} Architecture}. The table below first defines the ChainIT terms used in this\nl paper and then the acronyms, external standards and protocols, and payments and regulatory\nl terms to which it refers.\par}
\tabgap{30.96}
\begin{acctab}{-2.16}{12.480}{3.36}{\carlito}{202934}
\trule{472.32}
\trow{21.60}{4F6228}{\tcf{145.44}{\carlito\bfseries\color[HTML]{FFFFFF} Term}\tc{326.88}{\carlito\bfseries\color[HTML]{FFFFFF} Executive meaning}}
\trule{472.32}
\trow{21.36}{EAF1DD}{\tcf{472.32}{\carlito\bfseries\color[HTML]{1B2A4A} ChainIT platform, protocol, and record terms}}
\trule{472.32}
\trow{43.92}{FFFFFF}{\tcf{145.44}{\carlito Subject of authority}\tc{326.88}{\carlito A verified individual, a group under quorum/separation rules, an organization\nl through an authorized representative, or a permitted software agent.\nl Scheduled workflow is an initiation mechanism, not a fifth subject class.}}
\trule{472.32}
\trow{31.44}{FFFFFF}{\tcf{145.44}{\carlito Agent Subject Profile}\tc{326.88}{\carlito Workload registration, key hierarchy, and containment controls; establishes\nl what the agent is, not a new source of authority.}}
\trule{472.32}
\trow{31.44}{FFFFFF}{\tcf{145.44}{\carlito ARP (Authority Resolution\nl \href{https://www.pactvera.com/}{Pactvera}) / Agent Authority VDT}\tc{326.88}{\carlito The governing organizational authority record / append-only evidence of a\nl bounded agent delegation. Present validity is resolved at reliance.}}
\trule{472.32}
\trow{31.44}{FFFFFF}{\tcf{145.44}{\carlito APP / CPP}\tc{326.88}{\carlito Versioned Authority Policy Profile / Compliance Policy Profile selected for the\nl reliance event. Neither creates authority absent the governing grant.}}
\trule{472.32}
\trow{31.44}{FFFFFF}{\tcf{145.44}{\carlito BRE (Business Rules Engine) /\nl Workflow Engine}\tc{326.88}{\carlito Deterministic predicate evaluation / organization-configured composition\nl into risk tier where applicable, disposition, and downstream workflow.}}
\trule{472.32}
\trow{56.40}{FFFFFF}{\tcf{145.44}{\carlito Compliance Decision VDT}\tc{326.88}{\carlito The recorded, signed, time-bounded, purpose-specific compliance result.\nl Classified in Section 6.1 as development or pilot. It is distinct from the\nl Compliance Decision Permit, the input supplied to the \href{https://chainit.com/insights/chainit-launches-provable-authority-as-u-s-generative-ai-enabled-fraud-losses-are-projected-to-reach-40-billion-by-2027/}{Authority Protocol};\nl neither is payment authority.}}
\trule{472.32}
\trow{31.44}{FFFFFF}{\tcf{145.44}{\carlito SAC / EAC}\tc{326.88}{\carlito Proposal/API-level Session Authorization Credential / exact-transaction,\nl audience-bound, short-lived, single-use Execution Authorization Credential.}}
\trule{472.32}
\trow{43.92}{FFFFFF}{\tcf{145.44}{\carlito Canonical transaction digest}\tc{326.88}{\carlito Hash of the exact governed object under a defined schema and encoding.\nl Material changes require a new decision; security depends on the\nl cryptographic and enforcement assumptions.}}
\trule{472.32}
\trow{43.68}{FFFFFF}{\tcf{145.44}{\carlito Wallet Execution Profile (WEP)}\tc{326.88}{\carlito Versioned wallet/custody and signing profile defining supported assets,\nl signer controls, execution boundary, recovery, and evidence; not a substitute\nl for business authority.}}
\trule{472.32}
\end{acctab}
\pagetop
\tabgap{-10.32}
\begin{acctab}{-2.16}{12.480}{3.36}{\carlito}{202934}
\trule{472.32}
\trow{21.36}{4F6228}{\tcf{145.44}{\carlito\bfseries\color[HTML]{FFFFFF} Term}\tc{326.88}{\carlito\bfseries\color[HTML]{FFFFFF} Executive meaning}}
\trule{472.32}
\trow{31.44}{FFFFFF}{\tcf{145.44}{\carlito Reservation}\tc{326.88}{\carlito Atomic hold of applicable budget or capacity before EAC issuance; distinct\nl from external funds settlement and from an optional provisional review hold.}}
\trule{472.32}
\trow{31.44}{FFFFFF}{\tcf{145.44}{\carlito \href{https://www.pactvera.com/}{Pactvera} / VDT}\tc{326.88}{\carlito Commercial transaction-logic and evidence framework / Validated Data\nl Token recording validated data, decisions, or lifecycle events.}}
\trule{472.32}
\trow{31.44}{FFFFFF}{\tcf{145.44}{\carlito \href{https://chainit.com/}{Valitorum} / Supplemental\nl Valitorum}\tc{326.88}{\carlito Sealed completed-or-terminal evidence graph / linked later exception\nl evidence that preserves the original.}}
\trule{472.32}
\trow{31.44}{FFFFFF}{\tcf{145.44}{\carlito Sovereignty boundary}\tc{326.88}{\carlito Separation preventing the model from obtaining unrestricted\nl payment/custody credentials or determining final execution authority.}}
\trule{472.32}
\trow{56.40}{FFFFFF}{\tcf{145.44}{\carlito Deterministic control services}\tc{326.88}{\carlito The ChainIT services, outside the agent and its reasoning, that resolve\nl identity, authority, policy, evidence, status, capacity, and approvals and reach\nl the final decision on whether a proposed action may proceed. Technical\nl material sometimes calls these the control plane.}}
\trule{472.32}
\trow{56.40}{FFFFFF}{\tcf{145.44}{\carlito \href{https://chainit.com/product/identity-verification/}{ChainIT ID} / ChainIT Org ID}\tc{326.88}{\carlito ChainIT\textquotesingle{}s verified identity services for individuals and for organizations,\nl respectively. \href{https://chainit.com/product/business-verification/}{Org ID} establishes the verified organization on whose behalf an\nl ARP is executed; ChainIT ID establishes the verified individuals who act as\nl principals, approvers, or delegates.}}
\trule{472.32}
\trow{56.40}{FFFFFF}{\tcf{145.44}{\carlito Authority Protocol}\tc{326.88}{\carlito The ChainIT protocol defined in CIT-PA-WP-7.0 that resolves identity,\nl delegation, policy, evidence, capacity, approvals, and credentials to\nl determine session eligibility and transaction eligibility. Only the complete\nl \href{https://chainit.com/insights/chainit-launches-provable-authority-as-u-s-generative-ai-enabled-fraud-losses-are-projected-to-reach-40-billion-by-2027/}{Authority Protocol} resolves eligibility; no single input does.}}
\trule{472.32}
\trow{56.40}{FFFFFF}{\tcf{145.44}{\carlito Compliance Protocol}\tc{326.88}{\carlito The ChainIT protocol defined in CIT-PC-WP-4.1 that assembles current,\nl purpose-specific compliance evidence and produces transaction-specific\nl compliance decisions. Its output is one input to the \href{https://chainit.com/insights/chainit-launches-provable-authority-as-u-s-generative-ai-enabled-fraud-losses-are-projected-to-reach-40-billion-by-2027/}{Authority Protocol} and is\nl not payment authority.}}
\trule{472.32}
\trow{56.40}{FFFFFF}{\tcf{145.44}{\carlito \href{https://chainit.com/white-papers/}{Transaction Truth} Architecture}\tc{326.88}{\carlito The formal name of the umbrella ChainIT architecture (CIT-TT-EWP-2.1 and\nl CIT-TT-TCC-2.1) for verified identity, authority, compliance, exact-transaction\nl execution, settlement, and evidence across wallets, custody, and payment\nl rails. Complete Commerce is the commercial scope of that architecture.}}
\trule{472.32}
\trow{56.16}{FFFFFF}{\tcf{145.44}{\carlito ChainIT Pay}\tc{326.88}{\carlito ChainIT\textquotesingle{}s payment execution and settlement capability, which connects a\nl governed transaction to supported and qualified card, ACH, wire, instant-\nlh payment, stablecoin, wallet, or partner rail profiles. It does not give an agent\nl unrestricted route choice.}}
\trule{472.32}
\trow{68.88}{FFFFFF}{\tcf{145.44}{\carlito CAAP (ChainIT Agentic Authority\nl Protocol)}\tc{326.88}{\carlito The protocol through which an agent presents its delegated authority, and\nl the compliance status of the individual and organization behind it, to a\nl relying party. It carries the Agent Subject Profile, Agent Authority \href{https://chainit.com/product/data-tokenization/}{VDT} (called\nl the Authority VDT in some ChainIT material), SAC, and per-request proof. It\nl can work alongside x402 or CAPP. Not payment authority.}}
\trule{472.32}
\trow{68.64}{FFFFFF}{\tcf{145.44}{\carlito CAPP (ChainIT Agentic Payment\nl Protocol)}\tc{326.88}{\carlito The protocol through which an authorized agent pays, evaluated against its\nl delegated spend limits and designed to be built into \href{https://chainit.com/product/digital-pay/}{ChainIT Pay} or\nl implemented separately. The Payment \href{https://chainit.com/product/data-tokenization/}{VDT} referred to in some ChainIT\nl material corresponds to the payment’s decision, credential lifecycle, and\nl outcome records in the evidence graph. Classified in Section 6.1 as proposed.}}
\trule{472.32}
\end{acctab}
\pagetop
\tabgap{-10.32}
\begin{acctab}{-2.16}{12.480}{3.36}{\carlito}{202934}
\trule{472.32}
\trow{21.36}{4F6228}{\tcf{145.44}{\carlito\bfseries\color[HTML]{FFFFFF} Term}\tc{326.88}{\carlito\bfseries\color[HTML]{FFFFFF} Executive meaning}}
\trule{472.32}
\trow{56.40}{FFFFFF}{\tcf{145.44}{\carlito Agent Registration VDT}\tc{326.88}{\carlito The versioned record establishing a registered workload: its organization,\nl responsible party, tenant, deployment, software identity, tool and API scope,\nl risk class, attestation method, registered public key, and status reference. It is\nl the evidentiary core of the Agent Subject Profile.}}
\trule{472.32}
\trow{43.92}{FFFFFF}{\tcf{145.44}{\carlito Session Eligibility Decision VDT}\tc{326.88}{\carlito The recorded decision, reached at final Allow, that a registered workload\nl under a valid delegation may be issued a SAC for defined proposal and API\nl activity. It is not a payment credential.}}
\trule{472.32}
\trow{56.40}{FFFFFF}{\tcf{145.44}{\carlito Transaction Policy Decision VDT}\tc{326.88}{\carlito The recorded decision on one exact transaction digest: the policy and\nl evidence versions relied on, the risk tier where applicable, the disposition,\nl and the controls still required. A recorded decision is not a reusable\nl execution credential.}}
\trule{472.32}
\trow{43.92}{FFFFFF}{\tcf{145.44}{\carlito Execution Authorization Lifecycle\nl VDT}\tc{326.88}{\carlito The record that preserves an EAC\textquotesingle{}s issuance and its terminal handling\nl (consumed, expired, canceled, or rejected), so that the short-lived\nl operational EAC need not itself be published as a ledger artifact.}}
\trule{472.32}
\trow{43.92}{FFFFFF}{\tcf{145.44}{\carlito Evidence Assertion VDT}\tc{326.88}{\carlito A signed statement from an evidence source about a fact relied on at a\nl reliance event, carrying issuer, subject, audience, status, and freshness\nl semantics. Classified in Section 6.1 as development or pilot.}}
\trule{472.32}
\trow{56.40}{FFFFFF}{\tcf{145.44}{\carlito Compliance Decision Permit}\tc{326.88}{\carlito The signed, time-bounded, purpose-specific output of the Compliance\nl Protocol supplied to the \href{https://chainit.com/insights/chainit-launches-provable-authority-as-u-s-generative-ai-enabled-fraud-losses-are-projected-to-reach-40-billion-by-2027/}{Authority Protocol} as one input. Classified in Section\nl 6.1 as a proposed protocol control; its Allow does not establish session\nl eligibility or payment authority.}}
\trule{472.32}
\trow{93.60}{FFFFFF}{\tcf{145.44}{\carlito Dispositions: Allow, Review,\nl Hold, Reject, Prohibit,\nl Stale/Unknown}\tc{326.88}{\carlito The controlled outcomes of policy evaluation. Allow (and final Allow after all\nl required controls resolve) is the only state that can support reservation and\nl an EAC. Review routes to a permitted decision process; Hold suspends\nl pending evidence or process; Reject declines the proposal; Prohibit applies\nl where evidence and policy establish a mandatory restriction; Stale/Unknown\nl applies where required evidence or status is out of date or unavailable. All\nl non-Allow states do not execute.}}
\trule{472.32}
\trow{81.36}{FFFFFF}{\tcf{145.44}{\carlito Autonomous band / step-up}\tc{326.88}{\carlito The range of activity inside a grant within which deterministic controls may\nl permit execution without a fresh human approval for each transaction / the\nl additional controls, approvals, or human decision path that policy requires\nl when a proposal falls outside that band or a trigger condition (new payee,\nl changed destination, higher value, different rail, material evidence change)\nl occurs.}}
\trule{472.32}
\trow{43.92}{FFFFFF}{\tcf{145.44}{\carlito Proposal-routing authority}\tc{326.88}{\carlito Separately granted authority permitting an agent to submit a proposal that\nl exceeds its autonomous band to a human decision path. It confers no\nl autonomous execution authority for that proposal.}}
\trule{472.32}
\trow{56.16}{FFFFFF}{\tcf{145.44}{\carlito Reliance event / freshness\nl bound}\tc{326.88}{\carlito The moment at which a relying party evaluates authority, status, and\nl evidence before acting / the maximum age, propagation delay, or clock\nl tolerance that the applicable profile accepts for a status or evidence source\nl before the result is treated as stale.}}
\trule{472.32}
\end{acctab}
\pagetop
\tabgap{-10.32}
\begin{acctab}{-2.16}{12.480}{3.36}{\carlito}{202934}
\trule{472.32}
\trow{21.36}{4F6228}{\tcf{145.44}{\carlito\bfseries\color[HTML]{FFFFFF} Term}\tc{326.88}{\carlito\bfseries\color[HTML]{FFFFFF} Executive meaning}}
\trule{472.32}
\trow{68.88}{FFFFFF}{\tcf{145.44}{\carlito Qualified adapter / execution\nl boundary}\tc{326.88}{\carlito The rail-specific component that independently reconstructs and validates\nl the exact instruction, verifies required current state, consumes the EAC once,\nl submits, and records outcomes / the enforcement point at which that occurs.\nl The boundary is effective only where no direct API, operator, queue,\nl recovery, or custody path can bypass it.}}
\trule{472.32}
\trow{43.92}{FFFFFF}{\tcf{145.44}{\carlito Reservation ledger}\tc{326.88}{\carlito The serialized ledger that atomically reserves capacity against per-transaction\nl and shared aggregate limits before EAC issuance, so that concurrent\nl proposals cannot consume the same available capacity.}}
\trule{472.32}
\trow{56.40}{FFFFFF}{\tcf{145.44}{\carlito Evidence graph}\tc{326.88}{\carlito The linked set of \href{https://chainit.com/product/data-tokenization/}{VDTs} and records (proposal, decisions, reservation,\nl approvals, credential lifecycle, submission, outcome, reconciliation,\nl exceptions) for one transaction lifecycle; sealed by \href{https://chainit.com/}{Valitorum} when its\nl completeness rule is met.}}
\trule{472.32}
\trow{56.40}{FFFFFF}{\tcf{145.44}{\carlito Material field}\tc{326.88}{\carlito Any field whose change alters the economic or legal meaning of a\nl transaction, including payee, account, amount, asset, chain, rail, material fee,\nl or commercial term. A changed material field invalidates the prior digest and\nl requires a new decision.}}
\trule{472.32}
\trow{68.64}{FFFFFF}{\tcf{145.44}{\carlito Quorum; separation of duties;\nl maker-checker}\tc{326.88}{\carlito Quorum: the required number of independently authorized approvers for a\nl decision. Separation of duties: the rule that no single person or path may\nl both initiate and approve, or both author policy and administer evidence.\nl Maker-checker: the conventional two-person control in which one party\nl prepares an instruction and a different party approves it.}}
\trule{472.32}
\trow{68.88}{FFFFFF}{\tcf{145.44}{\carlito Idempotency key / nonce}\tc{326.88}{\carlito A unique identifier attached to an instruction so that a repeated submission\nl can be recognized and not executed twice / a single-use value that prevents a\nl captured request or credential from being replayed. Technical event\nl ingestion, economic action, and general-ledger posting each require their\nl own idempotency controls.}}
\trule{472.32}
\trow{56.40}{FFFFFF}{\tcf{145.44}{\carlito Kill switch}\tc{326.88}{\carlito A control that stops new governed activity within the narrowest safe scope\nl (agent, delegation, session or key, tenant, destination, provider, wallet, rail,\nl or execution service). It does not recall an already submitted external\nl instruction.}}
\trule{472.32}
\trow{56.40}{FFFFFF}{\tcf{145.44}{\carlito Laboratory, shadow mode, and\nl live reliance}\tc{326.88}{\carlito Deployment stages. Laboratory: integrated testing with no live value. Shadow\nl mode: the deterministic control services evaluate real activity in parallel\nl while an existing process remains authoritative. Live reliance: their decisions\nl govern live-value execution for a declared, approved profile.}}
\trule{472.32}
\trow{31.44}{FFFFFF}{\tcf{145.44}{\carlito MVP}\tc{326.88}{\carlito Minimum viable product: an early implementation sufficient to validate an\nl approach, not a production-grade or generally available service.}}
\trule{472.32}
\trow{68.64}{FFFFFF}{\tcf{145.44}{\carlito Evidence-only, preflight advice,\nl enforced execution gate}\tc{326.88}{\carlito The three modes a deployment may declare. Evidence-only records decisions\nl without controlling execution; preflight advice informs an external system\nl that retains control; an enforced execution gate is the only mode in which\nl non-Allow states are prevented from executing. A deployment may claim\nl only the mode actually implemented.}}
\trule{472.32}
\end{acctab}
\pagetop
\tabgap{-10.32}
\begin{acctab}{-2.16}{12.480}{3.36}{\carlito}{202934}
\trule{472.32}
\trow{21.36}{4F6228}{\tcf{145.44}{\carlito\bfseries\color[HTML]{FFFFFF} Term}\tc{326.88}{\carlito\bfseries\color[HTML]{FFFFFF} Executive meaning}}
\trule{472.32}
\trow{68.88}{FFFFFF}{\tcf{145.44}{\carlito CIT document identifiers}\tc{326.88}{\carlito ChainIT publication codes. PA: \href{https://chainit.com/insights/chainit-launches-provable-authority-as-u-s-generative-ai-enabled-fraud-losses-are-projected-to-reach-40-billion-by-2027/}{Provable Authority}; PC: \href{https://chainit.com/white-papers/}{Provable Compliance};\nl TT: Transaction Truth; AC: Agentic Complete Commerce. WP: white paper;\nl EWP: executive white paper; TCC: technical and compliance companion;\nl PILOT: pilot measurement and validation plan. The trailing number is the\nl controlling version.}}
\trule{472.32}
\trow{31.44}{FFFFFF}{\tcf{145.44}{\carlito Scientia Potentia Est II, LLC}\tc{326.88}{\carlito The ChainIT affiliate that owns the intellectual property, patent applications,\nl and publications referenced in this paper.}}
\trule{472.32}
\trow{21.60}{EAF1DD}{\tcf{472.32}{\carlito\bfseries\color[HTML]{1B2A4A} Cryptographic, key-management, and infrastructure terms}}
\trule{472.32}
\trow{43.92}{FFFFFF}{\tcf{145.44}{\carlito API}\tc{326.88}{\carlito Application programming interface: a defined software interface through\nl which one system requests actions or data from another. In this paper, API\nl activity is what a SAC permits; it is not payment authority.}}
\trule{472.32}
\trow{68.64}{FFFFFF}{\tcf{145.44}{\carlito Digest; hash; canonicalization}\tc{326.88}{\carlito A hash is a fixed-length fingerprint computed from data such that any change\nl to the data changes the fingerprint. A digest is the hash of the canonical\nl transaction. Canonicalization is the deterministic ordering and encoding of a\nl data object under a specified schema so that the same business object always\nl produces the same hash.}}
\trule{472.32}
\trow{56.40}{FFFFFF}{\tcf{145.44}{\carlito JCS (RFC 8785)}\tc{326.88}{\carlito JSON Canonicalization Scheme, an Internet Engineering Task Force\nl informational specification for producing a single canonical serialization of a\nl JSON object. One documented serialization approach; not a substitute for\nl business-field definitions.}}
\trule{472.32}
\trow{43.92}{FFFFFF}{\tcf{145.44}{\carlito Sender-constrained credential}\tc{326.88}{\carlito A credential bound to a cryptographic key held by the party that presents it,\nl so that a copy of the credential is useless without the key. SACs, per-request\nl proofs, and EACs are sender-constrained under the declared profile.}}
\trule{472.32}
\trow{56.40}{FFFFFF}{\tcf{145.44}{\carlito Attestation}\tc{326.88}{\carlito Evidence, typically produced by hardware or a trusted service, about the\nl identity and integrity of the software, configuration, or key that generated a\nl request. Attestation assurance depends on the actual configuration and does\nl not establish that the model understood its business objective.}}
\trule{472.32}
\trow{43.92}{FFFFFF}{\tcf{145.44}{\carlito Workload key / ephemeral\nl session key}\tc{326.88}{\carlito The rotatable long-lived key registered to a workload / the short-lived key it\nl authorizes for one session. A stable logical identifier preserves lineage across\nl rotation without making an old key permanently acceptable.}}
\trule{472.32}
\trow{93.84}{FFFFFF}{\tcf{145.44}{\carlito TPM; TEE; KMS; HSM}\tc{326.88}{\carlito Trusted Platform Module: a hardware chip that stores keys and supports\nl attestation. Trusted Execution Environment: an isolated processor\nl environment that protects code and data in use. Key Management Service: a\nl managed service that generates, stores, and controls use of cryptographic\nl keys. Hardware Security Module: a dedicated tamper-resistant device for key\nl storage and cryptographic operations. Each can protect keys or support\nl attestation; none is proof of business authority.}}
\trule{472.32}
\trow{55.92}{FFFFFF}{\tcf{145.44}{\carlito MPC wallet}\tc{326.88}{\carlito A wallet in which the signing key is never assembled in one place; multi-party\nl computation lets several independent parties jointly produce a signature,\nl each holding only a share. Classified in Section 6.1 as development or\nl minimum viable product.}}
\trule{472.32}
\end{acctab}
\pagetop
\tabgap{-10.32}
\begin{acctab}{-2.16}{12.480}{3.36}{\carlito}{202934}
\trule{472.32}
\trow{21.36}{4F6228}{\tcf{145.44}{\carlito\bfseries\color[HTML]{FFFFFF} Term}\tc{326.88}{\carlito\bfseries\color[HTML]{FFFFFF} Executive meaning}}
\trule{472.32}
\trow{56.40}{FFFFFF}{\tcf{145.44}{\carlito Nitro Enclaves}\tc{326.88}{\carlito Amazon Web Services Nitro Enclaves, isolated compute environments that\nl run alongside a cloud instance with no persistent storage, interactive access,\nl or external networking, used here as one component of the MPC wallet\nl baseline.}}
\trule{472.32}
\trow{56.40}{FFFFFF}{\tcf{145.44}{\carlito ZKP}\tc{326.88}{\carlito Zero-knowledge proof: a cryptographic proof that a statement is true without\nl revealing the underlying data. A signed pass/fail assertion is not automatically\nl a ZKP; where a ZKP is used, its statement, bindings, context, freshness, and\nl verification method must be identified.}}
\trule{472.32}
\trow{43.92}{FFFFFF}{\tcf{145.44}{\carlito Selective disclosure}\tc{326.88}{\carlito Presenting only the attributes or proofs a specific audience requires for a\nl specific purpose, rather than the full underlying record. It does not exempt a\nl transaction from required identification, retention, or reporting.}}
\trule{472.32}
\trow{21.60}{EAF1DD}{\tcf{472.32}{\carlito\bfseries\color[HTML]{1B2A4A} External standards and agent protocols}}
\trule{472.32}
\trow{43.92}{FFFFFF}{\tcf{145.44}{\carlito IETF; RFC}\tc{326.88}{\carlito Internet Engineering Task Force, the body that publishes internet technical\nl standards, and Request for Comments, the numbered document series in\nl which those standards and informational specifications appear.}}
\trule{472.32}
\trow{43.68}{FFFFFF}{\tcf{145.44}{\carlito OAuth 2.0}\tc{326.88}{\carlito The IETF authorization framework under which a resource owner permits a\nl client application scoped access to resources without sharing credentials. It\nl restricts technical access; it does not by itself establish business authority.}}
\trule{472.32}
\trow{31.44}{FFFFFF}{\tcf{145.44}{\carlito OAuth Rich Authorization\nl Requests (RAR, RFC 9396)}\tc{326.88}{\carlito An OAuth 2.0 extension (May 2023) allowing a client to request fine-grained,\nl structured authorization data rather than simple scopes.}}
\trule{472.32}
\trow{56.40}{FFFFFF}{\tcf{145.44}{\carlito DPoP (RFC 9449)}\tc{326.88}{\carlito OAuth 2.0 Demonstrating Proof of Possession (September 2023), a\nl mechanism that binds an access token to a key the client proves it holds,\nl providing sender-constraining and replay protection. DPoP alone does not\nl bind the complete business meaning of a request body.}}
\trule{472.32}
\trow{56.40}{FFFFFF}{\tcf{145.44}{\carlito OWASP; LLM06:2025 Excessive\nl Agency}\tc{326.88}{\carlito Open Worldwide Application Security Project, a nonprofit that publishes\nl application security guidance. LLM06:2025 Excessive Agency is the entry in its\nl Top 10 for large language model applications identifying excessive\nl functionality, permissions, and autonomy as failure mechanisms.}}
\trule{472.32}
\trow{56.40}{FFFFFF}{\tcf{145.44}{\carlito Indirect prompt injection}\tc{326.88}{\carlito An attack in which instructions hidden in content an AI agent reads (a web\nl page, document, tool response, or message from another agent) cause the\nl agent to act outside its intended task. One reason enforcement sits outside\nl the agent\textquotesingle{}s own reasoning.}}
\trule{472.32}
\trow{56.40}{FFFFFF}{\tcf{145.44}{\carlito UCP; AP2}\tc{326.88}{\carlito Universal Commerce Protocol, an open specification for agent-driven\nl commerce interactions, and Agent Payments Protocol, its associated\nl payment component describing signed checkout commitments and payment\nl mandates tied to checkout state.}}
\trule{472.32}
\trow{31.44}{FFFFFF}{\tcf{145.44}{\carlito ACP}\tc{326.88}{\carlito Agentic Commerce Protocol, an open specification for AI agents to complete\nl purchases with merchants, cited here as a candidate integration surface.}}
\trule{472.32}
\trow{31.20}{FFFFFF}{\tcf{145.44}{\carlito A2A}\tc{326.88}{\carlito Agent2Agent Protocol, an open specification for communication and task\nl coordination between independent AI agents.}}
\trule{472.32}
\end{acctab}
\pagetop
\tabgap{-10.32}
\begin{acctab}{-2.16}{12.480}{3.36}{\carlito}{202934}
\trule{472.32}
\trow{21.36}{4F6228}{\tcf{145.44}{\carlito\bfseries\color[HTML]{FFFFFF} Term}\tc{326.88}{\carlito\bfseries\color[HTML]{FFFFFF} Executive meaning}}
\trule{472.32}
\trow{43.92}{FFFFFF}{\tcf{145.44}{\carlito MCP}\tc{326.88}{\carlito Model Context Protocol, an open specification through which AI models\nl connect to external tools and data sources; its authorization specification\nl (November 25, 2025) is the version referenced.}}
\trule{472.32}
\trow{31.44}{FFFFFF}{\tcf{145.44}{\carlito x402}\tc{326.88}{\carlito An open specification for machine-initiated payments over the web using the\nl HTTP 402 status code, cited here as a candidate integration surface.}}
\trule{472.32}
\trow{43.92}{FFFFFF}{\tcf{145.44}{\carlito Visa Trusted Agent Protocol:}\tc{326.88}{\carlito Visa\textquotesingle{}s specification, introduced in 2025, for merchants to recognize trusted AI\nl agents and the consumer instructions they carry, cited here as a candidate\nl integration surface.}}
\trule{472.32}
\trow{43.92}{FFFFFF}{\tcf{145.44}{\carlito Mastercard Agent Pay}\tc{326.88}{\carlito Mastercard\textquotesingle{}s program, introduced in 2025, for registering AI agents and using\nl tokenized credentials in agent-initiated card payments, cited here as a\nl candidate integration surface.}}
\trule{472.32}
\trow{21.60}{EAF1DD}{\tcf{472.32}{\carlito\bfseries\color[HTML]{1B2A4A} Payments and regulatory terms}}
\trule{472.32}
\trow{43.92}{FFFFFF}{\tcf{145.44}{\carlito Payment rail}\tc{326.88}{\carlito A network or system over which value is transferred: card networks, ACH,\nl wire, instant-payment systems, or blockchain networks. Each rail has its own\nl qualified adapter, finality characteristics, and evidence.}}
\trule{472.32}
\trow{81.12}{FFFFFF}{\tcf{145.44}{\carlito Web3 wallet; stablecoin;\nl custody; escrow}\tc{326.88}{\carlito Web3 wallet: software or hardware that holds the keys controlling\nl blockchain-based assets. Stablecoin: a digital asset designed to hold a stable\nl value against a reference such as the U.S. dollar. Custody: holding assets or\nl the keys that control them on behalf of another. Escrow: holding assets\nl pending satisfaction of agreed conditions. A \href{https://www.pactvera.com/}{Pactvera} is not, by itself, a\nl licensed custody or escrow service.}}
\trule{472.32}
\trow{68.88}{FFFFFF}{\tcf{145.44}{\carlito ACH; wire; instant payment; card}\tc{326.88}{\carlito Automated Clearing House, the U.S. batch electronic funds transfer network\nl governed by the Nacha Operating Rules. Wire: real-time gross settlement\nl transfer between banks, for example over Fedwire. Instant payment: near-\nlh real-time final transfers such as FedNow or RTP. Card: transactions over the\nl card networks, in which authorization precedes clearing and settlement.}}
\trule{472.32}
\trow{68.88}{FFFFFF}{\tcf{145.44}{\carlito Authorization; settlement;\nl payout; finality}\tc{326.88}{\carlito Authorization: approval to execute an exact instruction. Settlement: the\nl actual transfer of value between institutions. Payout: delivery of funds to the\nl merchant or recipient. Finality: the point after which a transfer cannot be\nl reversed by the rail. A signed instruction is not settlement, and EAC\nl consumption is not evidence of settlement.}}
\trule{472.32}
\trow{43.92}{FFFFFF}{\tcf{145.44}{\carlito General ledger}\tc{326.88}{\carlito The organization\textquotesingle{}s book of account. Ledger posting is separately controlled\nl from technical event ingestion and economic action so that duplicate\nl callbacks cannot create duplicate entries.}}
\trule{472.32}
\trow{68.64}{FFFFFF}{\tcf{145.44}{\carlito AML/CFT}\tc{326.88}{\carlito Anti-money laundering and countering the financing of terrorism: the\nl program, customer due diligence, monitoring, and reporting obligations\nl imposed on financial institutions under the Bank Secrecy Act and comparable\nl laws in other jurisdictions. This paper does not replace an institution\textquotesingle{}s\nl AML/CFT program.}}
\trule{472.32}
\end{acctab}
\pagetop
\tabgap{-10.32}
\begin{acctab}{-2.16}{12.480}{3.36}{\carlito}{202934}
\trule{472.32}
\trow{21.36}{4F6228}{\tcf{145.44}{\carlito\bfseries\color[HTML]{FFFFFF} Term}\tc{326.88}{\carlito\bfseries\color[HTML]{FFFFFF} Executive meaning}}
\trule{472.32}
\trow{68.88}{FFFFFF}{\tcf{145.44}{\carlito Sanctions screening}\tc{326.88}{\carlito Checking parties, locations, and transactions against lists and programs\nl administered by the U.S. Treasury\textquotesingle{}s Office of Foreign Assets Control and\nl equivalent authorities. In this paper, a potential match routes to Hold or\nl Review; Prohibit applies only where evidence and policy establish a\nl mandatory restriction.}}
\trule{472.32}
\trow{68.64}{FFFFFF}{\tcf{145.44}{\carlito Customer identification}\tc{326.88}{\carlito The requirement, under the Customer Identification Program rules issued\nl pursuant to the Bank Secrecy Act and often called know-your-customer, that\nl a financial institution verify the identity of each customer. Verified principal\nl identity in this architecture supports, but does not replace, a regulated\nl institution\textquotesingle{}s own program.}}
\trule{472.32}
\end{acctab}
\pagetop
\vgap{-15.36}
\section*{References and Source Basis}
\vgap{12.49}
{\fontsize{10bp}{12.950bp}\selectfont\bfseries Controlling ChainIT publications:\par}
\vgap{12.96}
{\fontsize{10bp}{12.960bp}\selectfont\itshape {\upshape [1] ChainIT.} \href{https://chainit.com/insights/chainit-launches-provable-authority-as-u-s-generative-ai-enabled-fraud-losses-are-projected-to-reach-40-billion-by-2027/}{Provable Authority}: A Protocol for Verifiable Authority Resolution and Control Across Human,\nl Organizational, and Agentic Transactions. {\upshape CIT-PA-WP-7.0. September 1, 2026. Final whitepaper.}\par}
\vgap{12.96}
{\fontsize{10bp}{12.960bp}\selectfont\itshape {\upshape [2] ChainIT.} \href{https://chainit.com/white-papers/}{Provable Compliance}: Runtime Compliance Evidence and Transaction-Specific Decisioning in the\nl ChainIT Compliance Protocol. {\upshape CIT-PC-WP-4.1. September 2026. Final v4.1 whitepaper.}\par}
\vgap{12.96}
{\fontsize{10bp}{12.960bp}\selectfont [3] ChainIT. {\itshape ChainIT \href{https://chainit.com/white-papers/}{Transaction Truth}: Stablecoins, Web3 Wallets, and Multi-Rail Commerce.} CIT-TT-EWP-\nlh 2.1. Executive Core Edition, September 17, 2026. Formatted Executive Core Edition.\par}
\vgap{12.96}
{\fontsize{10bp}{12.960bp}\selectfont [4] ChainIT. {\itshape ChainIT \href{https://chainit.com/white-papers/}{Transaction Truth}: Stablecoins, Web3 Wallets, and Multi-Rail Commerce - Technical and}\nl {\itshape Compliance Companion.} CIT-TT-TCC-2.1. September 2026. In particular: D.1-D.5, exact-transaction and\nl finality sections, Appendix D status matrix, and conformance appendices.\par}
\vgap{12.97}
{\fontsize{10bp}{12.950bp}\selectfont\bfseries Validation and application foundations:\par}
\vgap{12.96}
{\fontsize{10bp}{12.960bp}\selectfont [5] ChainIT. {\itshape \href{https://chainit.com/insights/chainit-launches-provable-authority-as-u-s-generative-ai-enabled-fraud-losses-are-projected-to-reach-40-billion-by-2027/}{Provable Authority} - Pilot Measurement \& Validation Plan.} CIT-PA-PILOT-7.0 / Version 7.0,\nl August 2026. Controlled plan, not publicly distributed; Sections 4, 6-10. Referenced for validation design,\nl not completed results.\par}
\vgap{12.72}
{\fontsize{10bp}{12.960bp}\selectfont [6] ChainIT. {\itshape \href{https://chainit.com/white-papers/}{Provable Compliance} - Pilot Measurement \& Validation Plan.} CIT-PC-PILOT-4.1 / Version 4.1,\nl September 2026. Controlled plan, not publicly distributed; Sections 2, 4, 6-12 and test appendices.\par}
\vgap{12.96}
{\fontsize{10bp}{12.960bp}\selectfont [7] ChainIT. {\itshape ChainIT \href{https://chainit.com/white-papers/}{Transaction Truth} - Pilot Measurement \& Validation Plan.} CIT-TT-PILOT-2.1. September\nl 2026. Controlled validation plan, not publicly distributed; cohorts C-I, C-O, C-M, C-R, C-A, C-X;\nl conformance, finality, economic idempotency, and incident/recovery sections. No completion claim is\nl inferred from the plan.\par}
\vgap{12.96}
{\fontsize{10bp}{12.960bp}\selectfont [8] Scientia Potentia Est II, LLC. {\itshape System and Method for Managing Verified Digital Identities, Tokenized Assets,}\nl {\itshape and Conditional Transactions in a Blockchain-Based Marketplace.} Filed application materials; particularly\nl paragraphs [0013-0016] and the marketplace/fulfillment disclosure. Documentary source foundation, not\nl an issued-claim coverage opinion.\par}
\vgap{12.96}
{\fontsize{10bp}{12.960bp}\selectfont [9] Scientia Potentia Est II, LLC. {\itshape System and Method for Verifiable Tokenized Transaction Execution and}\nl {\itshape Conditional Compensation.} \href{https://www.pactvera.com/}{Pactvera} Applications A and B; particularly paragraphs [0002], [0012-0014], and\nl [0027-0029]. Documentary source foundation; legal effect and deployment are separate questions.\par}
\vgap{12.97}
{\fontsize{10bp}{12.950bp}\selectfont\bfseries External technical references:\par}
\vgap{12.97}
{\fontsize{10bp}{12.950bp}\selectfont\itshape {\upshape [10] IETF.} OAuth 2.0 Rich Authorization Requests. {\upshape RFC 9396, May 2023.} {\upshape \navylink{https://www.rfc-editor.org/rfc/rfc9396.html}{Official RFC 9396}}\par}
\vgap{12.96}
{\fontsize{10bp}{12.960bp}\selectfont\itshape {\upshape [11] IETF.} OAuth 2.0 Demonstrating Proof of Possession (DPoP). {\upshape RFC 9449, September 2023.} {\upshape \navylink{https://www.rfc-editor.org/rfc/rfc9449.html}{Official RFC}}\nl {\upshape \navylink{https://www.rfc-editor.org/rfc/rfc9449.html}{9449}}\par}
\vgap{12.72}
{\fontsize{10bp}{12.960bp}\selectfont [12] Rundgren, Jordan, and Erdtman. {\itshape JSON Canonicalization Scheme (JCS).} RFC 8785, June 2020,\nl Informational. \navylink{https://www.rfc-editor.org/rfc/rfc8785.html}{Official RFC 8785}\par}
\pagetop
\vgap{-0.95}
{\fontsize{10bp}{12.950bp}\selectfont [13] OWASP Gen AI Security Project. {\itshape LLM06:2025 Excessive Agency.} \navylink{https://genai.owasp.org/llmrisk/llm062025-excessive-agency/}{Official OWASP guidance}\par}
\vgap{12.97}
{\fontsize{10bp}{12.950bp}\selectfont [14] Universal Commerce Protocol. {\itshape UCP and AP2.} \navylink{https://ucp.dev/documentation/ucp-and-ap2/}{Official UCP/AP2 documentation}\par}
\vgap{12.96}
{\fontsize{10bp}{12.960bp}\selectfont [15] Agentic Commerce Protocol. Official project documentation and specification links. \navylink{https://www.agenticcommerce.dev/}{Official ACP}\nl \navylink{https://www.agenticcommerce.dev/}{project}\par}
\vgap{12.97}
{\fontsize{10bp}{12.950bp}\selectfont [16] Agent2Agent Protocol. Official specification, version available at review. \navylink{https://a2a-protocol.org/latest/specification/}{Official A2A specification}\par}
\vgap{12.96}
{\fontsize{10bp}{12.960bp}\selectfont [17] Model Context Protocol. {\itshape Authorization}, specification dated November 25, 2025. \navylink{https://modelcontextprotocol.io/specification/2025-11-25/basic/authorization}{Official MCP}\nl \navylink{https://modelcontextprotocol.io/specification/2025-11-25/basic/authorization}{authorization specification}\par}
\vgap{12.73}
{\fontsize{10bp}{12.950bp}\selectfont [18] x402. Official introduction and documentation. \navylink{https://docs.x402.org/introduction}{Official x402 documentation}\par}
\vgap{12.97}
{\fontsize{10bp}{12.950bp}\selectfont \href{https://usa.visa.com/about-visa/newsroom/press-releases.releaseId.21716.html}{[19] Visa. Trusted Agent Protocol. Official introduction and documentation.}\par}
\vgap{12.97}
{\fontsize{10bp}{12.950bp}\selectfont \href{https://www.mastercard.com/news/press/2025/april/mastercard-unveils-agent-pay-pioneering-agentic-payments-technology-to-power-commerce-in-the-age-of-ai/}{[20] Mastercard. Agent pay. Official announcement and documentation.}\par}
\vgap{12.97}
{\fontsize{10bp}{12.950bp}\selectfont \href{https://www.gartner.com/en/articles/ai-agents-pc1}{[21] Gartner. AI Agents: Powering New Business Models.}\par}
\vgap{12.97}
{\fontsize{10bp}{12.950bp}\selectfont \href{https://fortune.com/2025/07/23/ai-coding-tool-replit-wiped-database-called-it-a-catastrophic-failure/}{[22] Fortune. AI coding tool Replit wiped database and called it a catastrophic failure. July 23, 2025.}\par}
\vgap{12.96}
{\fontsize{10bp}{12.960bp}\selectfont \href{https://www.helpnetsecurity.com/2025/08/27/hundreds-of-salesforce-customer-orgs-hit-in-clever-attack-with-potentially-huge-blast-radius/}{[23] Help Net Security. Hundreds of Salesforce customer orgs hit in clever attack with potentially huge}\nl blast radius. August 27, 2025.\par}
\vgap{12.96}
{\fontsize{10bp}{12.960bp}\selectfont \href{https://chainit.com/the-authority-gap-no-c-suite-owner/}{[24] ChainIT. The Authority Gap Has No C-Suite Owner. Executive white paper, CIT-AGO-EWP-1.0,}\nl External online references were reviewed September 24, 2026. A deployment mapping must pin its own\nl applicable version or repository commit; a link to evolving documentation is not a conformance baseline.\nl External references support comparisons and proposed integration directions, not ChainIT deployment\nl claims.\par}

{\fontsize{10bp}{12.95bp}\selectfont\vgap{12.97}{\bfseries Related work (Section 7):}\par}
{\fontsize{10bp}{12.95bp}\selectfont\vgap{12.97}[25] J. H. Saltzer and M. D. Schroeder. {\itshape The Protection of Information in Computer Systems.} Proceedings of the IEEE 63(9):1278\textendash{}1308, 1975.\par}
{\fontsize{10bp}{12.95bp}\selectfont\vgap{12.97}[26] N. Hardy. {\itshape The Confused Deputy (or why capabilities might have been invented).} ACM SIGOPS Operating Systems Review 22(4):36\textendash{}38, 1988.\par}
{\fontsize{10bp}{12.95bp}\selectfont\vgap{12.97}[27] K. Greshake, S. Abdelnabi, S. Mishra, C. Endres, T. Holz and M. Fritz. {\itshape Not What You\textquotesingle{}ve Signed Up For: Compromising Real-World LLM-Integrated Applications with Indirect Prompt Injection.} Proceedings of the 16th ACM Workshop on Artificial Intelligence and Security (AISec), 2023. arXiv:\href{https://arxiv.org/abs/2302.12173}{2302.12173}.\par}
{\fontsize{10bp}{12.95bp}\selectfont\vgap{12.97}[28] A. Chan et al. {\itshape Visibility into AI Agents.} Proceedings of the 2024 ACM Conference on Fairness, Accountability, and Transparency (FAccT), 2024. arXiv:\href{https://arxiv.org/abs/2401.13138}{2401.13138}.\par}
{\fontsize{10bp}{12.95bp}\selectfont\vgap{12.97}[29] T. South, S. Marro, T. Hardjono, R. Mahari, C. D. Whitney, D. Greenwood, A. Chan and A. Pentland. {\itshape Authenticated Delegation and Authorized AI Agents.} arXiv:\href{https://arxiv.org/abs/2501.09674}{2501.09674}, 2025.\par}
{\fontsize{10bp}{12.95bp}\selectfont\vgap{12.97}[30] Q. Lan, A. Kaul, S. Jones and S. Westrum. {\itshape Zero-Trust Runtime Verification for Agentic Payment Protocols: Mitigating Replay and Context-Binding Failures in AP2.} arXiv:\href{https://arxiv.org/abs/2602.06345}{2602.06345}, 2026.\par}
{\fontsize{10bp}{12.95bp}\selectfont\vgap{12.97}[31] S. A. Crosby and D. S. Wallach. {\itshape Efficient Data Structures for Tamper-Evident Logging.} Proceedings of the 18th USENIX Security Symposium, pp. 317\textendash{}334, 2009.\par}
{\fontsize{10bp}{12.95bp}\selectfont\vgap{12.97}[32] ChainIT. {\itshape Distance from the Truth: Why Fragmented Merchant Underwriting Misses Risk, and What Source-Attributable Evidence Changes.} CIT-DTT-WP-2.1, September 29, 2026. arXiv:\href{https://arxiv.org/abs/2611.34696}{2611.34696}.\par}

\pagetop
\vgap{-15.36}
\section*{Publication and Important Notices}
\vgap{12.00}
{\fontsize{9bp}{12.480bp}\selectfont\color[HTML]{000000} This white paper and the information contained herein are the exclusive property of Scientia Potentia Est II, LLC and\nl are protected by United States and international copyright laws.\par}

{\fontsize{9bp}{12.45bp}\selectfont\color{black}\vgap{6.05}Third-party materials and marks remain subject to their respective owners\textquotesingle{} rights.\par}

\vgap{6.08}
{\fontsize{9bp}{12.420bp}\selectfont\color[HTML]{000000} This executive strategic and technical white paper does not constitute legal, regulatory, banking, custody, accounting,\nl tax, investment, security-certification, or patentability advice. It does not replace an institution\textquotesingle{}s AML/CFT, sanctions,\nl customer-identification, cybersecurity, custody, or risk-management program. Regulated activities should be\nl performed only by appropriately authorized ChainIT entities or qualified partners under the actual deployment and\nl contractual allocation.\par}
\vgap{5.82}
{\fontsize{9bp}{12.420bp}\selectfont\color[HTML]{000000} Architecture descriptions and proposed profile requirements do not establish general availability, universal rail or\nl jurisdiction coverage, tested performance, certification, or implementation-specific patent coverage. References to\nl patents and applications identify technical source foundations, not a representation that each feature falls within an\nl issued claim. Public release of new technical material remains subject to the applicable disclosure and patent-review\nl process.\par}
\vgap{6.06}
{\fontsize{9bp}{12.420bp}\selectfont\color[HTML]{000000} \href{https://www.pactvera.com/}{Pactvera}, \href{https://chainit.com/product/data-tokenization/}{VDTs}, and \href{https://chainit.com/}{Valitorum} are designed to preserve evidence relevant to identity, authority, assent, consideration,\nl conditions, execution, and outcome. Actual enforceability and admissibility depend on applicable law, jurisdiction,\nl transaction structure, and the relevant decision maker. Immutability describes intended integrity and resistance to\nl unauthorized alteration; it does not establish the original source\textquotesingle{}s accuracy or prove an event that was not adequately\nl observed.\par}
\vgap{6.08}
{\fontsize{9bp}{12.400bp}\selectfont\color[HTML]{000000} Security depends on the declared adversary model, implementation, key protection, assurance, source quality,\nl cryptographic choices, time/status services, enforcement coverage, and operational controls. This paper makes no\nl claim of universal fraud prevention, instantaneous global revocation, post-quantum certification, or exactly-once\nl execution across uncontrolled external systems.\par}

{\fontsize{9bp}{12.45bp}\selectfont\color{black}\vgap{6.05}ChainIT is a registered trademark of Scientia Potentia Est II, LLC. Distributed by arXiv under the arXiv.org perpetual, non-exclusive license.\par}

\end{document}